\documentclass[aps,twocolumn,amsmath,amssymb,longbibliography,superscriptaddress,prb,10pt]{revtex4-1} 
\usepackage[colorlinks=true,allcolors=blue,hypertexnames=false]{hyperref}
\usepackage{amsmath}
\usepackage{dsfont}
\usepackage{textcomp}
\usepackage{tabularx}
\usepackage{graphicx}
\usepackage{soul}
\usepackage{feynmp-auto}
\usepackage{footmisc}
\usepackage[export]{adjustbox}
\usepackage{wrapfig}
\usepackage{bbm}
\usepackage{xcolor}
\setcitestyle{numbers,square}

\newcommand{\rev}[1]{#1}
\newcommand{\lang}[1]{#1}

\makeatletter
\def\@bibdataout@aps{%
 \immediate\write\@bibdataout{%
  @CONTROL{%
   apsrev42Control%
   \longbibliography@sw{%
    ,author="48",editor="1",pages="0",title="0",year="1"%
   }{%
    ,author="48",editor="1",pages="0",title="",year="1"%
   }%
  }%
 }%
 \if@filesw
  \immediate\write\@auxout{\string\citation{apsrev42Control}}%
 \fi
}%
\makeatother

\newcommand{\beg}{\begin{equation}}
\newcommand{\en}{\end{equation}}
\newcommand{\bp}{\mathbf p}

\newcommand{\br}{\mathbf r}

\newcommand{\bn}{\mathbf n}

\newcommand \bel  {\begin{align}}
\newcommand \enl  {\end{align}}

\newcommand{\eps}{\epsilon}
\newcommand{\veps}{\varepsilon}

\renewcommand{\Re}{\mathrm{Re}}

\newcommand{\gc}{\check g}

\renewcommand{\Re}{\mathrm{Re}}

\newcommand{\Sc}{\check\Sigma}
\newcommand{\tc}{\check\tau_3}

\def\XXint#1#2#3{{\setbox0=\hbox{$#1{#2#3}{\int}$}
     \vcenter{\hbox{$#2#3$}}\kern-.5\wd0}}

\begin{document}

\title{Josephson spectroscopy of Higgs mode in Eliashberg superconductors}

\author{Maxim Dzero}
\affiliation{Department of Physics, Kent State University, Kent, Ohio 44242, USA}

\author{Alex Levchenko}
\affiliation{Department of Physics, University of Wisconsin-Madison, Madison, Wisconsin 53706, USA}

\date{\today}

\begin{abstract}
In superconductors with strong electron-phonon coupling the collective amplitude (Higgs) mode is a discrete energy level with energy $\hbar\omega_{\rm H}$ below the two-particle continuum $2\Delta$ and binding energy $\veps_{\rm b}\ll\Delta$. \lang{In a voltage-biased tunnel junction the ac Josephson current acts on each electrode as a pair field oscillating at the Josephson frequency $2eV/\hbar$. We show that the mode absorbs energy from the voltage source when $2eV=\hbar\omega_{\rm H}$, and that the dc current--voltage characteristic acquires a peak at $eV=\Delta-\veps_{\rm b}/2$. The weight of the peak scales with the junction resistance $R$ as $1/R^{2}$.} Because the onset of two-particle absorption at $eV=\Delta$ appears on the same current--voltage characteristic, the position of the peak gives the binding energy directly. \lang{The peak is a test of the bound state. It has no counterpart in the weak coupling theory, in which only an edge singularity at $eV=\Delta$ is present.} 
\end{abstract}

\maketitle
\section{Introduction} Theoretical studies of the collective amplitude mode in superconductors have a long history \cite{ASchmid1968,VolkovKogan1974,LittlewoodVarma1981,LittlewoodVarma1982,Volovik2014,Anderson2015,PekkerVarma2015}. \lang{These studies have shown that in the weak coupling Bardeen-Cooper-Schrieffer (BCS) theory of superconductivity the frequency of the amplitude mode coincides with the edge of the two-particle continuum} \cite{VolkovKogan1974,MoorVolkovEfetov2017,ChubukovHiggs2023,Nosov2025}. \lang{The amplitude mode is therefore an edge singularity of the continuum and not an isolated collective mode. It corresponds to a branch point, and not to a pole, of the longitudinal pair susceptibility} \cite{VolkovKogan1974,ChubukovHiggs2023,Nosov2025}. \lang{This coincidence persists, for example, in the presence of pair-breaking scattering, which separates the two-particle excitation threshold from the energy scale defined by the pairing amplitude \cite{AG1961,Larkin1965B,Rusinov1969a,Fominov2011}. The degeneracy is nevertheless accidental \cite{LiDzero2024,Kamenev2025}. It is lifted when the pairing kernel depends on the single-particle energy. In this case a relative shift} of the amplitude mode frequency $\omega_{\rm H}$ of the order $(\Delta/\omega_D)^2$ (here $\omega_D$ is the ultraviolet cutoff) inside the gap \lang{appears already in the BCS theory. Relative shifts of $\omega_{\rm H}$ of order unity, which correspond to a pole in the longitudinal pair susceptibility, were found in Refs.~\cite{Levitov2007,Uhrig2025,Uhrig2026}. These results were obtained with static kernels beyond the weak-coupling regime, at $\Delta\sim\omega_D$, where the retardation of the interaction and the mass renormalization that accompanies it cannot be neglected.}

\lang{The use of the tunneling of Cooper pairs as a probe of the pair susceptibility, which determines the spectrum of the collective modes of a superconductor, was proposed by Ferrell~\cite{Ferrell1969} and Scalapino~\cite{Scalapino1970}.} In their setup one electrode is superconducting, while the other is in the
normal state just above its critical temperature. \lang{In this geometry the pair field} of the superconducting electrode, oscillating at the Josephson frequency $2eV/\hbar$, drives the pairing fluctuations of the normal electrode,
and the resulting excess dc current \lang{is proportional to} the imaginary part of the pair susceptibility at the frequency $2eV/\hbar$.
This excess current was later observed by Anderson and Goldman~\cite{AndersonGoldman1970}. Below $T_c$ the same technique revealed the propagating phase mode~\cite{CarlsonGoldman1976} and a
feature at $2eV=2\Delta$, which was attributed both to the amplitude susceptibility~\cite{SchonAmbegaokar1979}
and to a Josephson tunneling anomaly at the same voltage~\cite{AspenGoldman1979}.

\begin{figure}[t]
\includegraphics[width=0.8\columnwidth]{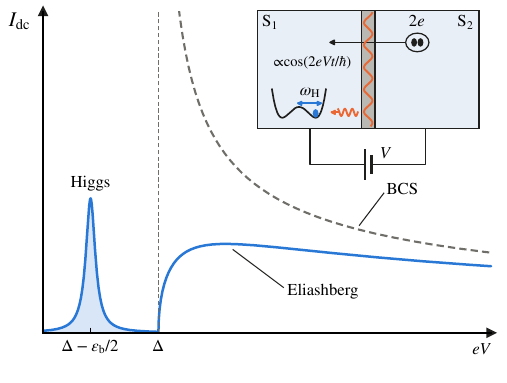}
\caption{\footnotesize Schematic dc current--voltage characteristic of a voltage-biased tunnel junction between two
strong-coupling superconductors near half the gap voltage. In the Eliashberg theory (solid line) the amplitude
mode produces \lang{a peak} at $eV=\Delta-\veps_{\rm b}/2$, below \lang{the onset} of two-quasiparticle absorption
at $eV=\Delta$. In the BCS theory (dashed line) only the edge singularity at $eV=\Delta$ remains. The binding energy
$\veps_{\rm b}$ has been exaggerated for clarity. Inset: a Cooper pair ($2e$) tunnels from S$_2$ to S$_1$. The tunneling
pair field, oscillating as $\cos(2eVt/\hbar)$, drives the oscillation of the order-parameter amplitude of S$_1$ at
frequency $\omega_{\rm H}$, shown as a ball oscillating about the minimum of the free energy.}
\label{Fig:schematic}
\end{figure}

Recently, Lee and Steiner~\cite{LeeSteiner2023} \lang{extended this idea} to a Josephson junction with unconventional superconductors at zero temperature, where a
collective mode of one electrode appears as a peak in the dc current at fourth order in the tunneling
amplitude or, equivalently, at order $1/R^{2}$. \lang{For the amplitude mode of an $s$-wave superconductor this peak coincides with the onset of the two-particle current at $eV=\Delta$. The collective modes of unconventional superconductors are not subject to this degeneracy} \cite{Awelewa2026,Kazi2026}. Later, Vallet and Cayssol~\cite{ValletCayssol2024} considered a tunnel junction between two $s$-wave superconductors in which the amplitude mode of
one electrode is excited by external THz radiation through its second-order coupling to the electromagnetic
field, while the junction serves as a detector. \lang{They found that the mode appears} in the photon-assisted structure of the
current--voltage characteristic and in an ac current at twice the radiation frequency. Most recently, Lahiri, Choi and
Trauzettel~\cite{Lahiri2025} showed that ac Josephson effect excites the $s$-wave amplitude mode in a
voltage-biased junction without any external irradiation. \lang{Since in the dc current the contribution of the mode cannot be separated from multiple Andreev reflection at the same voltage, they considered the ac current at twice the Josephson frequency}, which can dominate in transparent junctions between superconductors with different
gaps. \lang{These two studies are based on the weak coupling theory, in which the resonance with the amplitude mode is degenerate with the threshold of the two-particle continuum. In the dc current the excitation of the amplitude mode then coincides with the onset of two-particle absorption. The two contributions can be distinguished only through the ac harmonics or through the selection rules for photon-assisted processes.} 

\lang{In Eliashberg superconductors the degeneracy between the Higgs mode frequency and the two-particle continuum threshold is lifted by the retardation of the electron-phonon interaction.} 
The known manifestations of strong electron-phonon coupling, such as the enhanced ratio
$2\Delta/k_BT_c$, the enhanced specific-heat jump, the phonon structure in the tunneling density of states
and the reduced Josephson critical current, are quantitative corrections to quantities that already exist in
the BCS theory~\cite{Carbotte1990,FultonMcCumber1968}. \lang{The bound amplitude mode is different. The weak coupling theory does not contain this excitation unless the order parameter is coupled to another mode \cite{LittlewoodVarma1981,LittlewoodVarma1982}, and it exists only because the interaction is retarded. 

In Ref.~\cite{DY2026} the frequency of the amplitude mode in Eliashberg superconductors was computed within the Migdal-Eliashberg theory. It was shown that the renormalizations of the mass and of the pairing vertex lift the accidental degeneracy, so that the amplitude mode is separated from the two-particle continuum.} In particular, for a model with a single optical (Einstein) phonon with frequency $\Omega$, the amplitude mode binding energy $\veps_{\rm b}=2\Delta_g-\hbar\omega_{\rm H}$ has been found to be given by \cite{DY2026}
\beg\label{Binding}
\veps_{\rm b}\approx0.028\frac{\Delta_g^2}{\Omega}
\en
and $\Delta_g$ in Migdal-Eliashberg theory is given by the solution of the equation ${\rm Re}(\Delta_\eps)=\eps$ \cite{Carbotte1988,Marsiglio1991,Marsiglio2020} (see also Appendix \ref{AppendixA}).
\lang{Although the binding energy is small, $\veps_{\rm b}\ll \Delta_g$, in the strong coupling limit approximately a quarter of the spectral weight is carried by the discrete amplitude mode. This suggests that, besides terahertz (THz) spectroscopy \cite{Shimano2013,Shimano2014,Matsunaga2017,ShimanoTsuji2020}, the mode can be probed by techniques whose signal is determined by this spectral weight.}

Here we propose to probe the amplitude Higgs mode in Eliashberg superconductors via the ac Josephson effect.
Specifically, we consider ac Josephson effect between two superconductors with strong electron-phonon coupling separated by a thin insulating barrier with a dc voltage $V$ across it. Tunneling into the second superconductor adds to the self-energy of the first one a term $\delta\hat\Sigma(t_1,t_2)\propto|{\mathcal T}|^2$, where ${\mathcal T}$ is the tunneling matrix element. \lang{Its normal part depends only on $t_1-t_2$. It renormalizes the quasiparticle spectrum of the first superconductor and gives it a width. Both effects are of order $|{\mathcal T}|^2$ and are neglected here.} Its anomalous part depends on the mean time
$t=(t_1+t_2)/2$ as $e^{\pm 2ieV t/\hbar}$, i.e. it \lang{is a pair field} oscillating with the Josephson frequency $2eV/\hbar$.
\lang{This field has a longitudinal and a transverse component. The longitudinal component is the source for the amplitude channel and excites the amplitude mode when $2eV=\hbar\omega_{\rm H}$. The amplitude mode then absorbs energy from the voltage source, which delivers the power ${\cal P}=I_{\rm dc}V$ to the junction.} Since each Cooper pair that crosses the barrier deposits the energy $2eV=\hbar\omega_{\rm H}$ into one quantum of the amplitude mode, the absorption appears as a dc current $I_{\rm dc}={\cal P}/V$. Because the mode is a discrete energy level below the two-particle continuum, the dc current \lang{has a peak} at $eV=\Delta_g-\veps_{\rm b}/2=\hbar\omega_{\rm H}/2$, \lang{below half the gap voltage, at which the absorption by pairs of quasiparticles begins. This is illustrated in Fig.~\ref{Fig:schematic}.} \rev{In the weak coupling limit the expression for the dc current derived below reduces to the relation between the dc current and the pair susceptibility of Refs.~\cite{Ferrell1969,Scalapino1970}, which was used in the analysis of the experiment of Ref.~\cite{AndersonGoldman1970}.} We note the effect which we discuss here requires both electrodes to be out-of-equilibrium needed for the excitation of the amplitude mode. We will use the units $\hbar=1$ in what follows. 

\section{Main equations}\label{Sec:MainEqs}
We introduce the quasiclassical function defined in Keldysh and Nambu spaces \cite{Larkin1965,Kamenev2011}:
\begin{equation}\label{gc}
\gc_{\veps}({\bf r},t)=
\left(\begin{matrix}\hat{g}_{\veps}^R(\br,t) &\hat{g}_{\veps}^K (\br,t)\\0&\hat{g}_{\veps}^A(\br,t)\end{matrix}\right).
\end{equation}
\lang{The Josephson current will be analyzed with the quasiclassical Eilenberger equation} for a superconductor with strong electron-phonon coupling \cite{Eliashberg1972,LO1975,LO1977,DY2026}. For an electrode that is uniform and carries no vector potential,  this equation reads
\begin{equation}\label{eq:eilen}
\big[\eps\tc-\Sc_\eps(t)\stackrel{\circ},\gc_\eps(t)\big]_{-}+\frac{i}{2}\big[\tc,\partial_t\gc_\eps\big]_+=\check{\cal S}[\gc_\eps],
\end{equation}
where $[\hat{A},\hat{B}]_{\pm}=\hat{A}\hat{B}\pm\hat{B}\hat{A}$, $\check{\tau}_3=\hat{\tau}_3\otimes\hat{1}_{2\times 2}$, $\hat{\tau}_3$ is the third Pauli matrix acting in Nambu space, 
\beg\label{Self_Energy}
\Sc_\eps(t)=\begin{pmatrix}\hat\Sigma_\eps^R(t)\hat\tau_3&\hat\Sigma_\eps^K(t)\hat\tau_3\\0&\hat\Sigma_\eps^A(t)\hat\tau_3\end{pmatrix}
\en
is the self-energy part which contains both the order parameter and the electron-phonon collision integral, $\check{\Sigma}_\eps(t)=-\check{\Delta}_\eps(t)+\check{\Pi}_\eps(t)$  \cite{DY2026}, and
${f}\circ g$ is the Groenewold--Moyal product \cite{Kamenev2011} which involves the self-energy part only. Quasiclassical function \eqref{gc} satisfies the normalization condition $\gc\circ\gc=\check 1$. Finally, $\check{\cal S}[\gc_\eps]$ denotes the source term which generally describes the effects of the external fields applied to a superconductor. 

Equation \eqref{eq:eilen} describes each of the two electrodes in the junction separately. In the Josephson
junction the electrons may tunnel from one electrode to another. The tunneling produces a self-energy
correction in each electrode, and an external bias applied across the junction makes the anomalous part of
this correction oscillate in time.
For example, this correction to the self-energy in the left electrode to the lowest order in inverse junction resistance is given by 
\beg\label{SigmaTNeps}
\delta\check\sigma_L(\eps,t)=-i\gamma_T\,\check {\cal N}_\eps(t),
\en
where we introduced parameter
$\gamma_T=({4e^2\rho_{\rm L}R})^{-1}$
and $R^{-1}=4\pi e^2\rho_{\rm L}\rho_{\rm R}\langle|{\cal T}|^2\rangle$ defines the resistance of the junction in terms of the tunneling amplitude $|{\cal T}|$ and the corresponding densities of states $\rho_{\rm L,R}$ in the left and right electrodes.
Furthermore, in Keldysh space matrix $\check {\cal N}_\eps$ has the same structure as the self-energy \eqref{Self_Energy}, and each of its three entries ($R,A$ and $K$) are:
\beg\label{Neps}
\hat{\cal N}_\eps^X(t)=\begin{pmatrix}g^X_{\eps-eV}& e^{-2ieV t}f_\eps^X \\ -e^{2ieV t}f_\eps^X &-g^X_{\eps+eV}\end{pmatrix}.
\en
Here $g_\eps^X$ and $f_\eps^X$ are the normal and anomalous parts of the quasiclassical propagator in equilibrium (see Appendix \ref{AppendixA}). \lang{The diagonal part of $\delta\check\sigma_L(\eps,t)$ is static, while the anomalous part is the time-dependent pair field.} The even part of that field with respect to time drives the longitudinal (amplitude) channel in the left electrode, while its odd part drives the transverse (phase) channel.  

\subsection{Perturbative solution of the Eilenberger equation}
\lang{We solve the Eilenberger equation \eqref{eq:eilen} by perturbation theory up to the first order in $1/R$. It is convenient to introduce} the source field which contains the pairing part of \eqref{Neps} only
\beg\label{Sourceh2}
\hat{h}_\eps^X(t)=\hat{h}_{\eps}^Xe^{i\omega t}+\hat{h}_{\eps}^Xe^{-i\omega t}
\en
with $\omega=2eV$ and $\hat{h}_{\eps}^X=({\gamma_T}/{2})\hat{\tau}_2f_\eps^X$, 
so the Eilenberger equation we need to solve is the same as \eqref{eq:eilen} with the source term  
\beg\label{SourceS}
\check{\cal S}[\check{g}_\eps]=\big[\check{h}_\eps\stackrel{\circ},\gc_\eps\big]_{-}.
\en
The transverse ($\hat\tau_1$) component of the pair field \eqref{Neps} will be omitted from the source term $\big[\check{h}_\eps\stackrel{\circ},\gc_\eps\big]_{-}$,
 but not from the tunneling current. Given Eqs. (\ref{Sourceh2},\ref{SourceS}) we will look for the solution of the Eilenberger equation \eqref{eq:eilen} in the form
\beg\label{gansatz}
\check{g}_\eps(t)=\check{\cal G}_\eps+\delta\check{g}_{\eps}(\omega) e^{i\omega t}+\delta\check{g}_{\eps}(-\omega) e^{-i\omega t}
\en
and similarly for the self-energy (see Eq. \eqref{Separate} in Appendix \ref{AppendixB}). In the spatially homogeneous limit and in the presence of
particle--hole symmetry the amplitude and phase channels are decoupled, so the $\hat\tau_1$ component
does not contribute to the amplitude response $\delta\gc_\eps(\pm\omega)$.  In the absence of a bound state in the $\hat{\tau}_1$-channel, the phase response at $q=0$ has no spectral weight between zero frequency and $2\Delta_g$ at $T=0$. It therefore does not contribute to the dc current below the two-particle onset and is not considered here.

\lang{We need the first order corrections in powers of $1/R$ to the quasiclassical function $\check{g}$.} In Migdal-Eliashberg theory these corrections determine the corresponding changes in the retarded, advanced and Keldysh parts of the self-energy \eqref{Self_Energy} which we parametrize by
\beg\label{dSigmaRAK}
\delta\hat{\Sigma}_\eps^X(\omega)\hat{\tau}_3=a_\eps^X(\omega)\hat{\tau}_3+ib_\eps^X(\omega)\hat{\tau}_2, 
\en
($X=R,A,K$). It is convenient to take as
unknowns the total, i.e. tunneling-induced plus the tunneling source, coefficients $a^X_\eps(\omega)$ and $\tilde{b}^X_\eps(\omega)=b^X_\eps(\omega)-(i\gamma_T/2)f^X_\eps$, and consider them as the components of the column vector $[\psi_\eps^X]^T=\left(a_\eps^X ~\tilde{b}_\eps^X\right)$ with $\omega=2eV$. With $\delta\hat g^X_\eps$ expressed through them by
Eqs.~\eqref{Eq4dgRA} and \eqref{dgaFin} in Appendix \ref{AppendixB}, the self-consistent equations for the components of $\psi_\eps^X(\omega)$ become the dense linear system of equations
\begin{equation}\label{LinSys}
\big[{\mathbbm 1}-\check{\cal K}(\omega)\big]\check{\Psi}_\eps(\omega)=\check{\Psi}_{\rm ext},
\end{equation}
where $\check{\Psi}_\eps^T=(\psi_\eps^R~\psi_\eps^A~\psi_\eps^K)$, $\check{\cal K}(\omega)$ is the matrix operator on the right-hand sides of \eqref{ClosureRA} and \eqref{dsigmaKFin}.
The source vector $\check{\Psi}_{\rm ext}$ has only the entries $-(i\gamma_T/2)f^X_\eps$, including
the Keldysh one, which a classical pair field used in Ref. \cite{DY2026} did not have. 
\lang{As shown in Ref.~\cite{DY2026}, the Higgs mode corresponds to a zero eigenvalue of the matrix $1-{\cal K}(\omega)$. At $T=0$ one eigenvalue $\kappa(\omega)$ of this matrix vanishes at $\omega=\omega_{\rm H}$. We therefore separate the singular part of the solution of Eq.~\eqref{LinSys} from the regular one (see Eq.~\eqref{ChiwomDe} in Appendix~\ref{AppendixB}). We denote by $\check{v}$ and $\check{u}$} the corresponding right and left eigenvectors of the matrix $[{\mathbbm 1}-\check{\cal K}(\omega)]$. We note that $\check{v}\not =\check{u}^T$ because matrix $\check{\cal K}(\omega)$ is not symmetric. It follows that the solution of the linear system \eqref{LinSys} can be formally written as 
\begin{equation}\label{PsiPole}
\check{\Psi}(\omega)=\frac{\check{v}}{\kappa(\omega)}{(\check{u}\cdot\check{\Psi}_{\rm ext})}+\check{\Psi}_{\rm reg}(\omega),
\end{equation}
where $\check{\Psi}_{\rm reg}(\omega)$ denotes the regular, i.e. non-singular, part of the solution and we took into account that eigenvectors satisfy $\check{v}\cdot\check{u}=1$. 
\lang{According to Eq.~\eqref{PsiPole}, the corrections to the self-energy $\delta\check{\Sigma}_\eps(\omega)$ have a simple pole at $\omega=\omega_{\rm H}$. This pole produces the peak in the current--voltage characteristic of the junction.}

\subsection{Tunneling current}
For the current across the junction we found the following expression (see Appendix \ref{AppendixC} for details):
\beg\label{TunnelingCurrentFin}
I(t)=\frac{e\gamma_T\rho_L}{4}\int\limits_{-\infty}^\infty d\eps\;{\rm Tr}\,\left\{\hat{\tau}_3\big[\check{\cal N}_\eps(t)\stackrel{\circ},\check{g}_\eps(t)\big]_{-}^K\right\}.
\en
\lang{In what follows we consider identical superconductors on both sides of the barrier.} 
We can now insert \eqref{gansatz} into the expression for the current. In the linear order in powers of $\gamma_T$ we find two contributions. The first one is the dc-current which originates from the diagonal matrix elements in \eqref{Neps}:
\beg\label{TunnelingCurrent3}
\begin{aligned}
I_{1,{\rm qp}}=\frac{1}{eR}\int\limits_{-\infty}^\infty d\eps\, &\Re(g^R_\eps)\,\Re(g^R_{\eps-eV})\\&\times\left[n_F(\eps-eV)-n_F(\eps)\right],
\end{aligned}
\en
where $n_F(\eps)$ is the Fermi distribution function. Expression \eqref{TunnelingCurrent3} describes the quasiparticle current. The remaining time-dependent part of the current originating from the off-diagonal terms in \eqref{Neps} is given by the sum of two terms $I_{1,J}^{({\rm odd})}(t)$ and $I_{1,J}^{({\rm even})}(t)$ with
\beg\label{IJoseph}
\begin{aligned}
I_{1,J}^{({\rm even})}(t)&=\frac{\cos(2eVt)}{e R}\int\limits_{-\infty}^\infty d\eps\, \Re(f^R_\eps)\,\Re(f^R_{\eps-eV})\\&\times\left[n_F(\eps-eV)-n_F(\eps)\right], \\
I_{1,J}^{({\rm odd})}(t)&=-\frac{\sin(2eVt)}{2e R}\int\limits_{-\infty}^\infty d\eps\, \Re(f^R_\eps)\,\\&\times\left[{\rm Im}(f^R_{\eps-eV})+{\rm Im}(f^R_{\eps+eV})\right]\tanh\left(\frac{\eps}{2T}\right).
\end{aligned}
\en
Equations \eqref{TunnelingCurrent3} and \eqref{IJoseph} reproduce the result of Larkin and Ovchinnikov \cite{LO1966},
with the equilibrium functions of Eliashberg electrodes in place of the BCS ones. 

\begin{figure}[t]
\includegraphics[width=0.95\columnwidth]{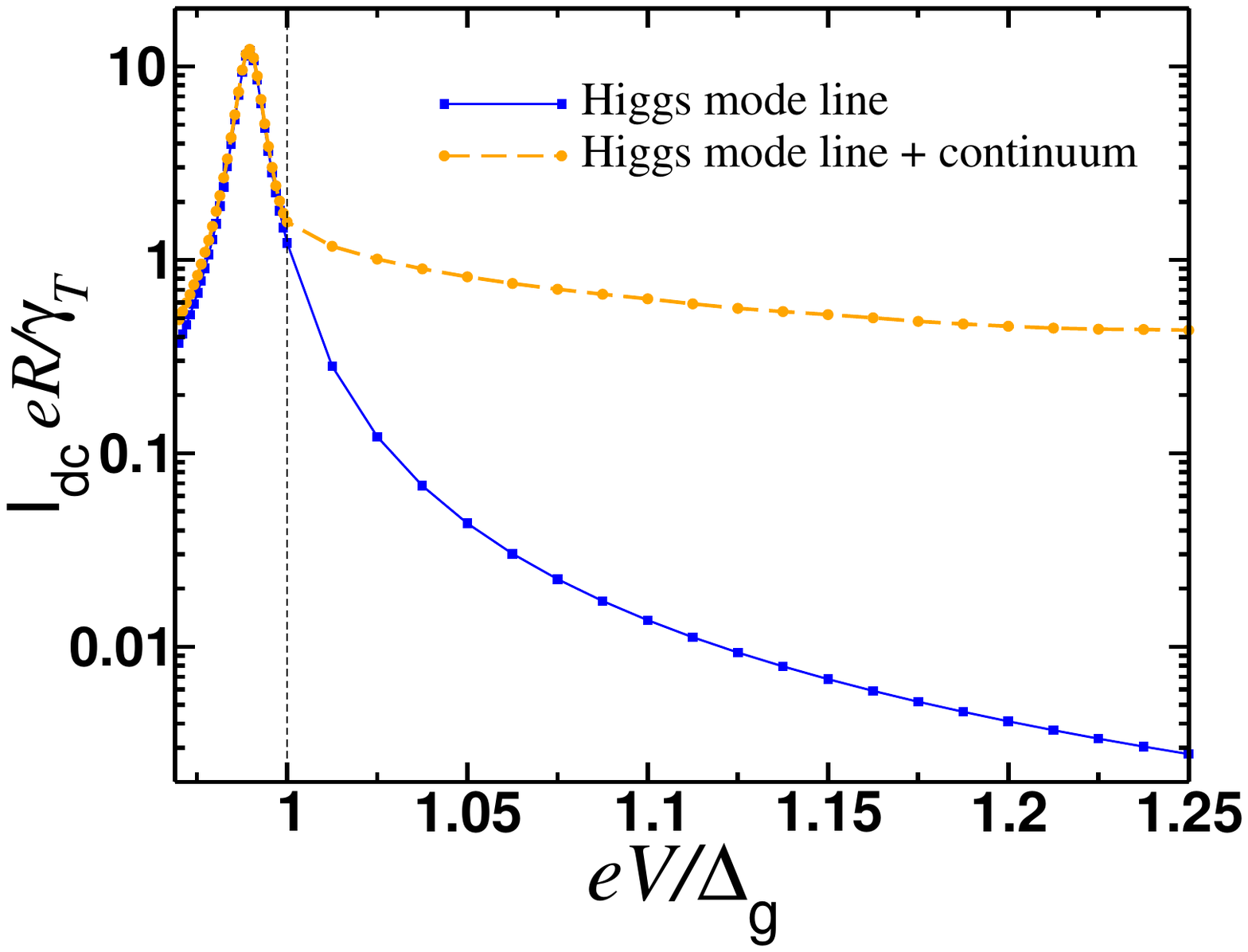}
\caption{DC tunneling current near the threshold $eV=\Delta_g$ for a junction between two identical
Eliashberg superconductors with a single Einstein phonon, dimensionless electron-phonon coupling constant $\lambda=3.25$ ($\Delta_g/\Omega=0.899$), at temperature $T/\Omega=0.005$. The current is of second order in the tunnel conductance and is shown in units of
$\gamma_T/eR$. Dashed (orange): real-axis solution of Eqs.~\eqref{ClosureRA} and
\eqref{dsigmaKFin} with the tunneling source \eqref{Sourceh2}, inserted in Eq.~\eqref{Ipdc}, which includes the response of both electrodes. Solid (blue), Higgs mode line: the pole
term of a fit of the computed response for $0.970\le eV/\Delta_g\le0.999$ to the damped-oscillator form
$C+A/(\omega_{\rm H}^2-\omega^2-i\omega\Gamma)$ and $\omega=2eV$. The line is centered at
$eV_{\rm H}=\Delta_g-\veps_{\rm b}/2=0.9895\,\Delta_g$ and carries the weight
$\int I_{\rm dc}\,dV\simeq0.13\,\gamma_T\Delta_g/e^2R$. Its width $\Gamma\simeq5.7\gamma$, and with it
the height of the peak, is set by the numerical broadening $\epsilon\to\epsilon+i\gamma$ with
$\gamma=2.2\times10^{-3}\,\Omega$, which is tied to the energy grid. For $eV>\Delta_g$ (thin vertical
line) the dashed curve contains only the two-quasiparticle continuum of the amplitude channel.
Symbols mark the bias values at which the equations were solved.}
\label{Fig:Idc}
\end{figure}

\lang{We now apply the same real-axis Keldysh formalism at the next order in $1/R$, at which the electrodes are driven out of equilibrium and the amplitude mode contributes to the current.} In the $O(1/R^2)$ we have two distinct contributions to the current denoted by $I_2^{(\pm)}(t)$ with
\beg\label{Ipm}
\begin{aligned}
I_2^{(+)}=\frac{1}{16eR}\int\limits_{-\infty}^\infty d\eps\;{\rm Tr}\,\left\{\hat{\tau}_3\big[\check{\cal N}_\eps(t)\stackrel{\circ},\delta\check{g}_{\eps}(\omega) e^{i\omega t}\big]_{-}^K\right\}
\end{aligned}
\en
and $I_2^{(-)}(t)=[I_2^{(+)}(t)]_{\omega\to-\omega}$.

\lang{The Higgs mode contributes at voltages below the two-particle continuum, $eV<\Delta_{g}$, where $I_{1,{\rm qp}}\approx 0$. We therefore consider the dc part of the current \eqref{Ipm}.} The diagonal part of the matrix in \eqref{Neps} does not
depend on $t$, while $\delta\check g_\eps(\pm2eV)$ carries the factor $e^{\pm2ieVt}$. By
Eq. \eqref{GMepstime} of Appendix \ref{AppendixB} their Moyal commutator keeps this factor, so it contributes to
\eqref{Ipm} only at the frequencies $\pm2eV$ and can be discarded. At order $O(1/R^2)$ the diagonal elements of \eqref{Neps}
give a dc current only together with the static response of the left electrode to the same matrix which was left out of Eq. (\ref{SourceS}). At $T=0$ that contribution vanishes for $eV<\Delta_g$, so it does not affect the line at $eV=\Delta_g-\veps_{\rm b}/2$. Assuming that the average over the period $2\pi/\omega$ has already been performed, we obtain the following result for the dc part of the tunneling current:
\beg\label{Ipdc}
I_{\rm dc}(V)=\frac{\gamma_T}{8eR}\,{\rm Re}\,{\cal J}(\omega),
\en
where as before we use $\omega=2eV$, 
\beg\label{IpdcJ}
{\cal J}(\omega)=\int\limits_{-\infty}^\infty\! d\eps
\Big[(f^R_\eps+f^A_\eps)\,\delta f^K_\eps+f^K_\eps\,(\delta f^R_\eps+\delta f^A_\eps)\Big]_{-\omega} .
\en
and functions $\delta f_\eps^{R(A)}$, $\delta f_\eps^K$ have been defined in Appendix \ref{AppendixC}. The subscript in \eqref{IpdcJ} means that $\delta f^X_\eps$ is computed from $\delta\check g_\eps(-2eV)$ (per unit of $\gamma_T/2$ which already appears as a pre-factor in \eqref{Ipdc}). Note that our expression (\ref{Ipdc}) is the total current for identical electrodes: the dc part of $I_2^{(-)}(t)$ is the complex conjugate of that of $I_2^{(+)}(t)$, which gives the real part, and the right electrode, driven by
the pair field of the left one, contributes an equal amount.

\begin{figure*}[t]
\includegraphics[width=\textwidth]{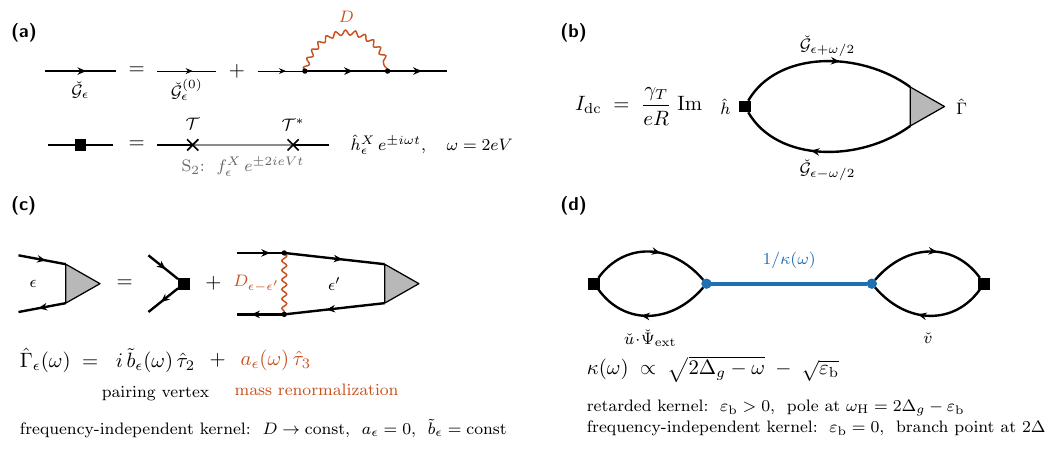}
\caption{\rev{Diagrams for the dc current of order $1/R^2$. (a) Thick line: equilibrium propagator $\check{\cal G}_\eps$ of an electrode in the Migdal-Eliashberg theory. It contains the self-energy with the phonon propagator $D$ (wavy line) and with the same thick line, i.e. it is determined self-consistently. Square: source vertex $\hat h^X_\eps e^{\pm i\omega t}$ with $\omega=2eV$ [Eq.~\eqref{Sourceh2}]. It consists of two tunneling events (crosses) connected by the anomalous propagator of the second electrode S$_2$ (gray line). (b) The dc current is the imaginary part of the bubble formed by the source vertex and the total vertex $\hat\Gamma$ (shaded triangle) [Eq.~\eqref{IdcX}]. (c) Ladder equation for the total vertex, which is equivalent to Eq.~\eqref{LinSys}. For a retarded interaction the vertex has two components, which depend on the energy $\eps$: the pairing vertex $\tilde b_\eps(\omega)$ and the response of the mass renormalization $a_\eps(\omega)$. For a frequency-independent kernel $a_\eps=0$ and $\tilde b_\eps$ does not depend on $\eps$, and the ladder reduces to the geometric series of Eq.~\eqref{XBCS}. (d) Near the threshold the bubble is determined by the propagator of the amplitude mode $1/\kappa(\omega)$ (thick blue line) [Eq.~\eqref{PsiPole}]. For a retarded kernel this propagator has a pole at $\omega_{\rm H}=2\Delta_g-\veps_{\rm b}$. For a frequency-independent kernel it has a branch point at $2\Delta$ [Eq.~\eqref{XEli}].}}
\label{Fig:diagrams}
\end{figure*}

\subsection{\rev{Relation to the pair susceptibility and the weak-coupling limit}}\label{Sec:PairSusc}
\rev{Equation \eqref{Ipdc} has the same structure as the relation between the dc current and the pair susceptibility proposed by Ferrell and Scalapino \cite{Ferrell1969,Scalapino1970}. To show this, we write Eq.~\eqref{Ipdc} in the form
\beg\label{IdcX}
I_{\rm dc}(V)=4e\,{\rm Im}\,X(2eV)=\frac{\gamma_T}{eR}\,{\rm Im}\,\tilde X(2eV),
\en
where $X(\omega)=\rho_{\rm L}\gamma_T^2\tilde X(\omega)$ and $\tilde X(\omega)=i{\cal J}(\omega)/8$. The function $X(\omega)$ is the response function of one electrode to the tunneling pair field \eqref{Sourceh2}. It is defined so that the electrode absorbs the power ${\cal P}=\omega\,{\rm Im}X(\omega)$, and Eq.~\eqref{IdcX} is the energy balance $I_{\rm dc}V=2{\cal P}$ for two identical electrodes.

The diagrams for $\tilde X(\omega)$ are shown in Fig.~\ref{Fig:diagrams}. The lines are the equilibrium propagators $\check{\cal G}_\eps$ of the Migdal-Eliashberg theory, which contain the phonon self-energy [Fig.~\ref{Fig:diagrams}(a)]. The source vertex $\hat h_\eps$ consists of two tunneling events connected by the anomalous propagator of the second electrode, taken at the energy $\eps$ of the pair. The current is given by the bubble in Fig.~\ref{Fig:diagrams}(b), in which one vertex is the source and the other is the total vertex
\beg\label{GammaVertex}
\hat\Gamma_\eps(\omega)=a_\eps(\omega)\hat\tau_3+i\tilde b_\eps(\omega)\hat\tau_2 .
\en
The total vertex satisfies the ladder equation of Fig.~\ref{Fig:diagrams}(c), in which the phonon propagator connects the two electron lines. Equation \eqref{LinSys} is this ladder equation written for the retarded, advanced and Keldysh components. A retarded interaction changes the vertex in two ways. Both components of $\hat\Gamma_\eps(\omega)$ depend on the energy $\eps$, and the vertex acquires the component $a_\eps(\omega)\hat\tau_3$. This component is the response of the mass renormalization $Z_\eps$ to the pair field and is absent for a frequency-independent pairing interaction.

In the weak-coupling limit the phonon propagator in Fig.~\ref{Fig:diagrams} is replaced by a constant. We denote by $g_0\ll1$ the corresponding dimensionless coupling constant and by $\omega_D\gg\Delta$ the cutoff. Then $Z_\eps=1$, $\Phi_\eps=\Delta$, $a_\eps(\omega)=0$, and $\tilde b_\eps(\omega)$ does not depend on $\eps$. The ladder becomes a geometric series, and at $T=0$ we find
\beg\label{XBCS}
\tilde X(\omega)=\Pi_{hh}(\omega)+\frac{\Pi_{1h}^2(\omega)}{g_0^{-1}-\Pi_{11}(\omega)} .
\en
Here
\beg\label{Piab}
\Pi_{\alpha\beta}(\omega)=\int\limits_0^{\infty}dy\,{\cal R}(y,\omega)\,\alpha(y)\,\beta(y),\qquad \alpha,\beta\in\{1,h\},
\en
the function $h(y)=\Delta/\sqrt{y^2+\Delta^2}$ is the anomalous function of the source electrode at the imaginary energy $iy$, and
\beg\label{Rkernel}
{\cal R}(y,\omega)=\frac{1+g_+g_--f_+f_-}{D_++D_-},
\en
where $D_\pm=[(y\mp i\omega/2)^2+\Delta^2]^{1/2}$, $g_\pm=(y\mp i\omega/2)/D_\pm$, $f_\pm=\Delta/D_\pm$, and $\omega\to\omega+i0$. The integral $\Pi_{11}$ is cut off at $y=\omega_D$. With the gap equation $g_0^{-1}=\int_0^{\omega_D}dy/\sqrt{y^2+\Delta^2}$ the denominator of Eq.~\eqref{XBCS} does not depend on the cutoff, and $g_0^{-1}-\Pi_{11}(\omega)=\varphi\cot\varphi$ with $\sin\varphi=\omega/2\Delta$ for $\omega<2\Delta$. We have verified numerically that Eqs.~\eqref{Ipdc}, \eqref{IpdcJ} and \eqref{AuxIpdc}, evaluated with a frequency-independent kernel, reproduce Eq.~\eqref{XBCS}.

The function
\beg\label{chiDelta}
\chi_\Delta(\omega)=\frac{\Pi_{11}(\omega)}{1-g_0\Pi_{11}(\omega)}
\en
is the longitudinal pair susceptibility of the BCS theory, i.e. the response of the pair amplitude to a uniform pair field. Since $[g_0^{-1}-\Pi_{11}]^{-1}=g_0[1+g_0\chi_\Delta]$, the singular part of Eq.~\eqref{XBCS} is the pair susceptibility multiplied by the square of the vertex $g_0\Pi_{1h}$. If the energy dependence of the source is neglected, $h(y)\to1$, Eqs.~\eqref{IdcX} and \eqref{XBCS} give
\beg\label{IdcScalapino}
I_{\rm dc}(V)=\frac{\gamma_T}{eR}\,{\rm Im}\,\chi_\Delta(2eV).
\en
This is the relation of Refs.~\cite{Ferrell1969,Scalapino1970}, in which the dc current is proportional to the imaginary part of the pair susceptibility at the frequency $2eV$ and to the square of the coupling constant of the pair field. The same relation was used in the analysis of the experiment of Anderson and Goldman~\cite{AndersonGoldman1970}. In that experiment the pair field was produced by an electrode with a larger gap, and its energy dependence could be neglected. In a junction between identical superconductors at $T=0$ the source $h(y)$ varies on the scale $\Delta$. This produces the vertices $\Pi_{1h}$ and the non-resonant term $\Pi_{hh}$ in Eq.~\eqref{XBCS}, but it does not change the singular factor.

For $\omega\to2\Delta$ the denominator of Eq.~\eqref{XBCS} vanishes as $g_0^{-1}-\Pi_{11}\simeq(\pi/2)\sqrt{(2\Delta-\omega)/\Delta}$. In the weak-coupling limit the pair susceptibility therefore has a branch point at $\omega=2\Delta$ and no pole. The current vanishes for $eV<\Delta$, and above the threshold
\beg\label{IdcEdge}
I_{\rm dc}(V)\simeq\frac{{\cal B}_0}{\sqrt2}\,\frac{\gamma_T}{eR}\sqrt{\frac{\Delta}{eV-\Delta}}
\en
for $eV-\Delta\ll\Delta$, where ${\cal B}_0=(2/\pi)\,\Pi_{1h}^2(2\Delta)\approx1.81$. This is the edge singularity shown by the dashed line in Fig.~\ref{Fig:schematic}.

In the Migdal-Eliashberg theory the factor $[g_0^{-1}-\Pi_{11}(\omega)]^{-1}$ is replaced by $1/\kappa(\omega)$ of Eq.~\eqref{PsiPole} [Fig.~\ref{Fig:diagrams}(d)]. Near the threshold the absorptive part of our numerical solution is described by
\beg\label{XEli}
\tilde X(\omega)\simeq\frac{{\cal B}}{\sqrt{(2\Delta_g-\omega)/\Delta_g}-\sqrt{\veps_{\rm b}/\Delta_g}}+{\rm const},
\en
where the constant is real. For $\lambda=3.25$ this expression with ${\cal B}=0.30$ agrees with the numerical ${\rm Im}\tilde X(\omega)$ to within $0.1\%$ in the interval $0.93<eV/\Delta_g<1.05$ \cite{SM}. It corresponds to $\kappa(\omega)\propto\sqrt{2\Delta_g-\omega}-\sqrt{\veps_{\rm b}}$, which is consistent with the square-root character of the threshold singularity discussed in Ref.~\cite{DY2026}. The expansion $\kappa(\omega)\simeq\kappa'(\omega_{\rm H})(\omega-\omega_{\rm H})$ used in Sec.~\ref{Sec:Results} is valid for $|\omega-\omega_{\rm H}|\ll\veps_{\rm b}$. For $\veps_{\rm b}=0$ Eq.~\eqref{XEli} has the branch point of the weak-coupling theory. For $\veps_{\rm b}>0$ it has, in addition, a pole at $\omega_{\rm H}=2\Delta_g-\veps_{\rm b}$ below the branch point. The current \eqref{IdcX} then consists of a line at $eV_{\rm H}=\omega_{\rm H}/2$ and of a continuum at $eV>\Delta_g$, which vanishes at the threshold as $\sqrt{eV-\Delta_g}$ \cite{SM}.}

\section{Results}\label{Sec:Results}
In Fig. \ref{Fig:Idc} we show the dependence of the dc current \eqref{Ipdc} on voltage obtained by using the results of the numerical solution of the linear system of equations \eqref{LinSys} \rev{(the numerical procedure is described in the Supplemental Material \cite{SM})}. \lang{The current $I_{\rm dc}(V)$ has a peak below the two-particle continuum.}

\lang{To estimate the height of the peak in Fig.~\ref{Fig:Idc} we use} the pole structure of the solution \eqref{PsiPole}.
Since the current \eqref{Ipdc} is linear in $\check\Psi$, the two terms of Eq.~\eqref{PsiPole} contribute to
${\cal J}(\omega)$ separately. The regular term $\check\Psi_{\rm reg}(\omega)$ gives a contribution which varies
slowly near $\omega_{\rm H}$, and we replace it by a constant $C$. In the singular term the eigenvalue has a
simple zero, $\kappa(\omega)\simeq\kappa'(\omega_{\rm H})(\omega-\omega_{\rm H})$, so that this term gives a simple
pole at $\omega=\omega_{\rm H}$. Near the pole $\omega_{\rm H}^2-\omega^2\simeq2\omega_{\rm H}(\omega_{\rm H}-\omega)$,
and the pole can be written in the form $A/(\omega_{\rm H}^2-\omega^2)$, where the amplitude $A$ is proportional to
$(\check u\cdot\check\Psi_{\rm ext})/\kappa'(\omega_{\rm H})$. Any process that damps the amplitude mode moves the
pole off the real axis to $\omega_{\rm H}-i\Gamma/2$, where $\Gamma$ is the width of the line. Since near the
resonance $\omega_{\rm H}^2-\omega^2-i\omega\Gamma\simeq-2\omega_{\rm H}(\omega-\omega_{\rm H}+i\Gamma/2)$, this gives
\begin{equation}\label{JFit}
{\cal J}(\omega)\simeq C+\frac{A}{\omega_{\rm H}^2-\omega^2-i\omega\Gamma},
\end{equation}
which is the damped-oscillator form used for the longitudinal pair susceptibility in Ref.~\cite{DY2026}. At
$T=0$ the bound mode has no decay channel in the present theory, and $\Gamma=0$. The finite width of the line
in Fig.~\ref{Fig:Idc} comes from the broadening used in the numerical solution \rev{\cite{SM}}. The
constants $A$, $C$, $\omega_{\rm H}$ and $\Gamma$ are obtained by fitting Eq.~\eqref{JFit} to the computed
${\cal J}(\omega)$ near the peak.

We can now use \eqref{JFit} to derive an approximate expression for the dc current carried by the resonant part of Eq. \eqref{PsiPole}: 
\begin{equation}\label{IH}
I_{\rm dc,H}(V)=\frac{\gamma_T}{8eR}\,{\rm Re}\,\left(\frac{A}{\omega_{\rm H}^2-\omega^2-i\omega\Gamma}\right),
\end{equation}
Function $I_{\rm dc,H}(V)$ has been evaluated with the fitted constants $A$ and $C$ near the peak and is shown by the solid blue curve in Fig.~\ref{Fig:Idc}. Outside the fitting region ($eV\geq \Delta_g$) the Higgs line is the continuation of \eqref{IH} and not a
fit to numerics.  As it was shown in Ref. \cite{DY2026}, its height is set by its width $\Gamma$, which vanishes in the absence of broadening. For $\Gamma\to 0$ the resonant line becomes a delta-function evaluated at $eV_{\rm H}$ with the weight given by 
\begin{equation}\label{IHweight}
\int I_{\rm dc, H}(V)\,dV\simeq 0.13\,\left(\frac{\gamma_T\Delta_g}{e^2R}\right).
\end{equation}
\lang{The Higgs line lies $\Delta_g-eV_{\rm H}\approx0.01\,\Delta_g$ below the onset of the continuum. According to Eq.~\eqref{IHweight}, its weight equals the weight of the continuum in Fig.~\ref{Fig:Idc} in the interval $\Delta_g\leq eV\lesssim1.2\,\Delta_g$, which is about twenty times wider than this shift.} Equivalently, a line of weight $W$ broadened to a width $\delta$ has the height
$2W/(\pi \delta)$. \lang{For $\delta=\veps_{\rm b}/2e$, when the width of the line equals its distance from the onset, its height is about $8\gamma_T/eR$, almost an order of magnitude above the continuum.} \rev{The line shape for a finite width, and the width below which the line is resolved as a separate feature, are given in the Supplemental Material~\cite{SM}.}

In the BCS theory the amplitude mode is degenerate with the energy of the two-particle excitation threshold and \lang{it appears only as} the $1/\sqrt{eV-\Delta}$ edge singularity \rev{[Eq.~\eqref{IdcEdge}]} shown by the dashed line in Fig.~\ref{Fig:schematic}. \lang{In the Migdal-Eliashberg theory this weight is divided between a discrete peak at $eV=\Delta-\veps_{\rm b}/2$ and a reduced continuum above $eV=\Delta$.}  The same edge singularity at $eV=\Delta$, without a peak below it, is expected in every theory in which the amplitude mode is not bound, including the non-equilibrium dynamical mean-field calculations of Ref.~\cite{Murakami2016}. The position of the peak
relative to half the gap voltage therefore \lang{tests both the existence of the bound state and the strong coupling regime of pairing.} 

For an experimentally relevant estimate of the voltage at which the peak is located we identify $\Omega$ with the logarithmic average phonon frequency of the Allen--Dynes
formula~\cite{AllenDynes1975}
\beg\label{omegalog}
\int_0^\infty\frac{d\omega}{\omega}\,\alpha^2F(\omega)\ln\left(\frac{\omega}{\omega_{\log}}\right)=0,
\en
where $\alpha^2F(\omega)$ is the Eliashberg spectral function. Thus $\omega_{\log}$ is the geometric mean of
the phonon frequencies with the weight $\alpha^2F(\omega)/\omega$, and it reduces to $\Omega$ for a single Einstein
phonon with $\alpha^2F(\omega)=({\lambda\Omega}/{2})\delta(\omega-\Omega)$.
With the tunneling gaps $\Delta_{g}=1.36$~meV for Pb and $1.84$~meV for Pb$_{0.65}$Bi$_{0.35}$~\cite{DynesRowell1975}
and $\omega_{\log}\approx4.9$~meV and $4.4$~meV, respectively~\cite{Gutowska2024}, Eq.~\eqref{Binding} gives
$\veps_{\rm b}\approx10~\mu$eV and $22~\mu$eV, so that the peak lies about $5~\mu V$ and $11~\mu$V below $eV=\Delta_{g}$.
\lang{The temperature does not have to be lower than the binding energy. In the model considered here there are no excitations with energy of order $\veps_{\rm b}$, and we have verified numerically that the position and the weight of the peak do not change for temperatures up to $T=5\veps_{\rm b}$} \rev{\cite{SM}. The conditions on the voltage resolution, on the homogeneity of the gap and on the temperature under which the peak can be observed are given in the Supplemental Material~\cite{SM}.}

\lang{Larkin and Ovchinnikov~\cite{LO1966} showed that}
a weak alternating voltage of frequency $\omega$ across a junction produces singularities of the dc current at
$eV+\hbar\omega=\Delta_1+\Delta_2$. When the alternating voltage with frequency $\omega=2eV/\hbar$ is generated by the Josephson current itself then the singularity lies at $3eV=\Delta_1+\Delta_2$. In their framework the electrodes remain in
equilibrium to zeroth order in the transparency of the barrier, and every structure in the current is a property of
the junction and of the external circuit. \lang{At constant voltage these singularities are therefore absent. The effect discussed here has a different origin. It is a property of the electrodes. The tunneling pair field drives the order parameter of each electrode, and the response of the electrode has a pole at $\omega_{\rm H}$. The resulting peak is present at constant voltage and lies at $2eV=\hbar\omega_{\rm H}$.} The continuum that starts at $eV=\Delta$
is the two-particle tunneling process discussed by Schrieffer and Wilkins~\cite{SchriefferWilkins1963},
in which a Cooper pair of one electrode breaks into two quasiparticles of the other. 

\section{Conclusions}
In this paper we have proposed that the amplitude mode of a strong-coupling superconductor can be detected in
a voltage-biased Josephson junction \lang{through a peak in the dc current. The pair field of one electrode, oscillating at the Josephson frequency, drives the collective amplitude mode of the other.} Since in the Migdal-Eliashberg theory the Higgs mode is a bound state below
the two-particle continuum, the current--voltage characteristic acquires a line at
$eV_{\rm H}=\Delta_g-\veps_{\rm b}/2$, separated from the onset of the two-particle current located at $eV=\Delta_g$.
The line appears at second order in the tunneling conductance, so that its weight scales as $1/R^2$. In the
model with the single optical (Einstein) phonon its shift from the onset is \lang{about one percent of the gap}, while the area under the peak equals the area under the continuum in the interval $\Delta_g\leq eV\lesssim1.2\,\Delta_g$, whose width is about twenty times the shift
$\Delta_g-eV_{\rm H}=\veps_{\rm b}/2$. \lang{In the weak coupling theory, where the frequency of the mode coincides with the threshold, there is no such peak in the dc current.} \rev{In this limit our expression for the current reduces to the relation of Ferrell and Scalapino between the dc current and the pair susceptibility \cite{Ferrell1969,Scalapino1970,AndersonGoldman1970}, which has a branch point at $2\Delta$ instead of a pole below it. A finite voltage resolution and an inhomogeneous gap broaden the line. The line remains a separate feature of the current--voltage characteristic if its width is smaller than $0.45\,\veps_{\rm b}/2e$ for a Lorentzian and $1.6\,\veps_{\rm b}/2e$ for a Gaussian line shape \cite{SM}.} \lang{To the best of our knowledge, the peak in the dc current predicted here would be the first effect of strong coupling in a phonon-mediated superconductor that is qualitative rather than quantitative. It is not a correction to the BCS result, but a spectral line that exists only because the pairing interaction is retarded.}

\begin{acknowledgments}
This work of MD was financially supported by the National Science
Foundation Grant No. DMR-2400484. The work of A. L. was financially supported by the National Science
Foundation Grant
No. DMR-2452658 and H. I. Romnes Faculty Fellowship 
provided by the University of Wisconsin-Madison Office of the
Vice Chancellor for Research and Graduate Education with
funding from the Wisconsin Alumni Research Foundation. The numerical calculations were performed using an allocation of computing time and other resources of the Ohio Supercomputer Center~\cite{OSC1987}.
The authors acknowledge the use of Anthropic's
Claude for cross-checking the analytical derivations, for independent
numerical verification of the results, and for figure preparation and
manuscript checking. All outputs of Claude were verified and validated by
the authors.
\end{acknowledgments}

\section*{Data availability} The data that support the findings of this article were generated by numerical evaluation of the analytical expressions derived herein and can be regenerated in full from the information given in the paper. For this reason the authors did not  deposit them in a public repository. The data and the codes that produce figures presented in this manuscript are available from the authors upon request. 

\begin{widetext}
\begin{appendix}
\section{Ground state}\label{AppendixA}
\lang{We first consider the solution of \eqref{eq:eilen} in equilibrium, where $\check{g}_{\eps}$ is stationary.} We denote this equilibrium value by $\check{\cal G}_\eps$ and write the following ansatz for its retarded and advanced components:
\beg\label{GRAEq}
\hat{\cal G}_\eps^{R(A)}=g_\eps^{R(A)}\hat{\tau}_3+if_\eps^{R(A)}\hat{\tau}_2.
\en
Given the form of the expression \eqref{GRAEq} we write for the retarded and advanced self-energy parts 
\beg\label{SigmaREqAnsatz}
\hat{\Sigma}_\eps^{R(A)}=\eps(1-Z_\eps^{R(A)})\hat{\tau}_0+\Phi_\eps^{R(A)}\hat{\tau}_1.
\en
Here $Z_\eps^R$ and $\Phi_\eps^R$ are functions to be determined self-consistently, and $g_{\eps}^A=-(g_\eps^R)^*$, $f_{\eps}^A=-(f_\eps^R)^*$. The phase of the equilibrium order parameter is set to zero, which is why \eqref{SigmaREqAnsatz} contains no $\hat{\tau}_2$ term. In equilibrium the Keldysh component of the self-energy is fixed by the fluctuation-dissipation theorem:
\beg\label{FDT}
\hat{\Sigma}_{\eps}^{K}=\left(\hat{\Sigma}_{\eps}^{R}
-\hat{\Sigma}_{\eps}^{A}\right)t_\eps, \quad t_\eps=\tanh\frac{\eps}{2T}.
\en
The same theorem gives, for the propagator,
\beg\label{GKParametrization}
\hat{\cal G}_\eps^K=\left(\hat{\cal G}_\eps^R-\hat{\cal G}_\eps^A\right)t_\eps.
\en
We also need to introduce the retarded, advanced and Keldysh parts of the physical phonon propagator $D$. They are defined in the same way as those of $G$. In the Fourier representation they are
\beg\label{DKRA}
\begin{aligned}
D^{R(A)}(\omega)&=\frac{2\Omega}{(\omega\pm i0)^2-\Omega^2}
\end{aligned}
\en
and $D^K(\omega)=-2\pi i[\delta(\omega+\Omega)+\delta(\omega-\Omega)]\coth(\Omega/2T)$ with $\Omega$ being the frequency of an optical phonon.
Substituting \eqref{SigmaREqAnsatz} and \eqref{GKParametrization} into the retarded part of self-energy and using the fact that the integrals of $\hat{g}^R_{\eps-\omega}D^A_\omega$ and of $\hat{g}^A_{\eps-\omega}D^R_\omega$ over $\omega$ vanish by analyticity, we obtain the following system of equations
\beg\label{EliEqsSet1}
{\begin{aligned}
\eps(1-Z_\eps^R)&=-\frac{i\pi\lambda\Omega}{4}\coth\left(\frac{\Omega}{2T}\right)\sum\limits_{s=\pm}g_{\eps+s\Omega}^R+\frac{\lambda\Omega}{4}\int d\eps'D_{\eps-\eps'}^R\textrm{Re}(g_{\eps'}^R)t_{\eps'}, \\
\Phi_\eps^R&=\frac{i\pi\lambda\Omega}{4}\coth\left(\frac{\Omega}{2T}\right)\sum\limits_{s=\pm}f_{\eps+s\Omega}^R-\frac{\lambda\Omega}{4}\int d\eps'D_{\eps-\eps'}^R\textrm{Re}(f_{\eps'}^R)t_{\eps'}.
\end{aligned}}
\en
Here $\lambda$ is the dimensionless coupling constant of the electron-phonon interaction. It remains to express $g_\eps^R$ and $f_\eps^R$ in terms of $Z_\eps^R$ and $\Phi_\eps^R$, which is accomplished using the Eilenberger equation in equilibrium,
\beg\label{EqMEEilen}
[\eps\hat{\tau}_3-\hat{\Sigma}_\eps^R\hat{\tau}_3,\hat{\cal G}_\eps^R]=0
\en
together with the normalization condition
$(\hat{\cal G}_\eps^R)^2=\hat{1}$. With the self-energy \eqref{SigmaREqAnsatz}
the solution is
\beg\label{GRclosure}
\hat{\cal G}_\eps^R=\frac{\eps Z_\eps^R\hat{\tau}_3+i\Phi_\eps^R\hat{\tau}_2}
{\sqrt{(\eps Z_\eps^R)^2-(\Phi_\eps^R)^2}}.
\en
Furthermore, the relation $\hat{\cal G}^A_\eps=-\hat{\tau}_3(\hat{\cal G}^R_\eps)^\dagger\hat{\tau}_3$ gives $\eps Z_\eps^A=(\eps Z_\eps^R)^*$ and $\Phi_\eps^A=(\Phi_\eps^R)^*$. 

The order parameter $\Delta(\eps)$ of the Introduction is the gap function $\Delta_\eps=\Phi_\eps^R/Z_\eps^R$, and the gap edge $\Delta_g$ is the root of $\textrm{Re}\Delta_\eps=\eps$, so that the pair-breaking threshold is $2\Delta_g$. \lang{It differs from the real part of the anomalous self-energy, $\textrm{Re}\,\Phi_\eps$, which enters the matrix $\check{\Delta}_\eps$ of \eqref{eq:eilen} in equilibrium. The two coincide in BCS theory}, where $Z_\eps=1$ and $\Phi_\eps$ is real.

\section{Perturbative solution of the Eilenberger equation}\label{AppendixB}
In this Section we will outline the solution of the Eilenberger equation \eqref{eq:eilen} by perturbation theory up to the first order in powers of $1/R$ or, alternatively, in powers of $\gamma_T$. It is convenient to introduce the source field which contains the pairing part of \eqref{Neps} only
\beg\label{Sourceh}
\hat{h}_\eps^X(t)=(-i\gamma_Tf_\eps^X)\cos(2eV t)(i\hat{\tau}_2),
\en
so we will be solving equation \eqref{eq:eilen} in the main text with the source term \eqref{SourceS} and \eqref{Sourceh}. For the self-energy part we write
\beg\label{Separate}
\Sc_\eps(t)=\check{\Sigma}_\eps+\delta\check{\Sigma}_{\eps}(\omega) e^{i\omega t}+\delta\check{\Sigma}_{\eps}(-\omega) e^{-i\omega t}
\en
Now we linearize \eqref{eq:eilen} with the source term given by \eqref{SourceS} and use the following expressions:
\beg\label{GMepstime}
\begin{aligned}
A_\eps e^{\frac{i}{2}\left(\stackrel{\leftarrow}\partial_\eps\stackrel{\rightarrow}\partial_t
-\stackrel{\leftarrow}\partial_t\stackrel{\rightarrow}\partial_\eps\right)}e^{i\omega t}=A_{\eps-\frac{\omega}{2}}e^{i\omega t}, \quad
e^{i\omega t}e^{\frac{i}{2}\left(\stackrel{\leftarrow}\partial_\eps\stackrel{\rightarrow}\partial_t
-\stackrel{\leftarrow}\partial_t\stackrel{\rightarrow}\partial_\eps\right)}B_\eps=B_{\eps+\frac{\omega}{2}}e^{i\omega t}.
\end{aligned}
\en
Then linearized equation is:
\beg\label{EilenLinearized}
\begin{aligned}
&\left[\left(\eps-\frac{\omega}{2}\right)\check{\tau}_3-\check{\Sigma}_{\eps-\frac{\omega}{2}}\right]\delta\check{g}_\eps-\delta\check{g}_\eps\left[\left(\eps+\frac{\omega}{2}\right)\check{\tau}_3-\check{\Sigma}_{\eps+\frac{\omega}{2}}\right]=
\left(\check{h}_\eps+\delta\check{\Sigma}_\eps\right)\check{\cal G}_{\eps+\frac{\omega}{2}}-\check{\cal G}_{\eps-\frac{\omega}{2}}\left(\check{h}_\eps+\delta\check{\Sigma}_\eps\right).
\end{aligned}
\en
Function $\delta\check{g}_\eps$ satisfies the normalization condition 
\beg\label{Norm4dgeps}
\check{\cal G}_{\eps-\frac{\omega}{2}}\delta\check{g}_\eps+\delta\check{g}_\eps\check{\cal G}_{\eps+\frac{\omega}{2}}=0.
\en
\paragraph{Retarded and advanced components.} With the normalization condition \eqref{Norm4dgeps} the solution of \eqref{EilenLinearized} for the retarded and advanced components is
\beg\label{Eq4dgRA}
{\delta\hat{g}_\eps^{R(A)}=\frac{\hat{\cal G}_{\eps-\frac{\omega}{2}}^{R(A)}\left(\hat{h}_\eps^{R(A)}+\delta\hat{\Sigma}_\eps^{R(A)}\hat{\tau}_3\right)\hat{\cal G}_{\eps+\frac{\omega}{2}}^{R(A)}-\left(\hat{h}_\eps^{R(A)}+\delta\hat{\Sigma}_\eps^{R(A)}\hat{\tau}_3\right)}{\eta_{\eps+\frac{\omega}{2}}^{R(A)}+\eta_{\eps-\frac{\omega}{2}}^{R(A)}}.}
\en
Here $\eta_\eps^A=-(\eta_\eps^R)^*$, $\eta_\eps^R=\sqrt{(\eps Z_\eps^R)^2-(\Phi_\eps^R)^2}$ and in $\eta_\eps^R$ the branch must be chosen so that 
${\;\textrm{Im}\,\eta_\eps^R>0\;}$ always holds. 

\paragraph{Keldysh component.} The Keldysh component obeys an equation of the same form, but its normalization condition \eqref{NormdgK} is more involved. We therefore use the standard decomposition of the Keldysh
component into its equilibrium-like part and the anomalous function
$\delta\hat g^a$ of Larkin and Ovchinnikov \cite{LO1975,LO1977},
here written for the linear response at frequency $\omega$:
\beg\label{ansatz4gK}
\delta\hat{g}_\eps^{K}(\omega)=\delta\hat{g}_\eps^{R}(\omega)t_{\eps+\frac{\omega}{2}}-t_{\eps-\frac{\omega}{2}}\delta\hat{g}_\eps^{A}(\omega)+\delta \hat{g}_\eps^a(\omega).
\en
This function must satisfy the following normalization condition
\beg\label{NormdgK}
\hat{\cal G}_{\eps-\frac{\omega}{2}}^{R}\delta\hat{g}_\eps^{K}+
\delta\hat{g}_\eps^{K}\hat{\cal G}_{\eps+\frac{\omega}{2}}^{A}+\hat{\cal G}_{\eps-\frac{\omega}{2}}^{K}\delta\hat{g}_\eps^{A}
+\delta\hat{g}_\eps^{R}\hat{\cal G}_{\eps+\frac{\omega}{2}}^{K}=0.
\en
Inserted into \eqref{NormdgK} together with \eqref{GKParametrization}, this gives the normalization condition for $\delta \hat{g}_\eps^a(\omega)$,
\beg\label{Norm4dGK}
\hat{\cal G}_{\eps-\frac{\omega}{2}}^R\delta\hat{g}_\eps^a(\omega)+\delta\hat{g}_\eps^a(\omega)\hat{\cal G}_{\eps+\frac{\omega}{2}}^A=0.
\en
The equation for $\delta\hat{g}_\eps^a$ is
\beg\label{Eq4dga}
\begin{aligned}
&\left(\eps-\frac{\omega}{2}-\hat{\Sigma}_{\eps-\frac{\omega}{2}}^R\right)\hat{\tau}_3\delta\hat{g}_\eps^a-\delta\hat{g}_\eps^a
\left(\eps+\frac{\omega}{2}-\hat{\Sigma}_{\eps+\frac{\omega}{2}}^A\right)\hat{\tau}_3+\hat{\cal R}_\eps^{R}t_{\eps+\frac{\omega}{2}}-\hat{\cal R}_\eps^{A}t_{\eps-\frac{\omega}{2}}=\hat{\cal R}_\eps^K,
\end{aligned}
\en
where
\beg\label{dRKRA}
\begin{aligned}
\hat{\cal R}_\eps^K&=\hat{\cal S}_\eps^R\hat{\cal G}_{\eps+\frac{\omega}{2}}^K+\hat{\cal S}_\eps^K\hat{\cal G}_{\eps+\frac{\omega}{2}}^A-\hat{\cal G}_{\eps-\frac{\omega}{2}}^K\hat{\cal S}_\eps^A-\hat{\cal G}_{\eps-\frac{\omega}{2}}^R\hat{\cal S}_\eps^K, \\
\hat{\cal R}_\eps^{R(A)}&=\hat{\cal S}_\eps^{R(A)}\hat{\cal G}_{\eps+\frac{\omega}{2}}^{R(A)}-\hat{\cal G}_{\eps-\frac{\omega}{2}}^{R(A)}\hat{\cal S}_\eps^{R(A)}.
\end{aligned}
\en
and we also introduced $\hat{\cal S}_\eps^X\equiv\hat h_\eps^X+\delta\hat\Sigma_\eps^X(\omega)\hat\tau_3$ ($X=R,A,K$). Using the normalization condition equation \eqref{Eq4dga} becomes 
\beg\label{FinalEq4dga}
\eta_{\eps-\frac{\omega}{2}}^R\hat{\cal G}_{\eps-\frac{\omega}{2}}^R\delta\hat{g}_\eps^a-\delta\hat{g}_\eps^a\hat{\cal G}_{\eps+\frac{\omega}{2}}^A
\eta_{\eps+\frac{\omega}{2}}^A=\hat{\cal R}_\eps^K-\hat{\cal R}_\eps^{R}t_{\eps+\frac{\omega}{2}}+\hat{\cal R}_\eps^{A}t_{\eps-\frac{\omega}{2}},
\en
The solution of \eqref{FinalEq4dga} is
\beg\label{dgaFin}
\delta\hat{g}_\eps^a=\frac{\hat{\cal G}_{\eps-\frac{\omega}{2}}^R\left[\hat{\cal R}_\eps^K-\hat{\cal R}_\eps^{R}t_{\eps+\frac{\omega}{2}}+\hat{\cal R}_\eps^{A}t_{\eps-\frac{\omega}{2}}\right]}{\eta_{\eps-\frac{\omega}{2}}^R+\eta_{\eps+\frac{\omega}{2}}^A}.
\en
\lang{The difference from the calculation of Ref.~\cite{DY2026} is that} the source field $\check{h}_\eps$ also has the Keldysh component $\hat{h}_\eps^K$.
\paragraph{Self-energy parts.} The unknowns are the components of the self-energy corrections which are functions of $\delta\check{g}_\eps$. We have
\beg\label{ClosureRA}
\begin{aligned}
&\delta\hat{\Sigma}_{\eps}^{R}(\omega)\hat{\tau}_3=\frac{\lambda\Omega}{8}\int{d\eps'}\left\{
\delta\hat{g}_{\eps'}^R(\omega)D_{\eps-\eps'}^K+\delta\hat{g}_{\eps'}^K(\omega)D_{\eps-\eps'}^R\right\}, \\
&\delta\hat{\Sigma}_{\eps}^{A}(\omega)\hat{\tau}_3=\frac{\lambda\Omega}{8}\int{d\eps'}\left\{
\delta\hat{g}_{\eps'}^A(\omega)D_{\eps-\eps'}^K+\delta\hat{g}_{\eps'}^K(\omega)D_{\eps-\eps'}^A\right\}.
\end{aligned}
\en
Finally, the closing relation for $\delta\hat{\Sigma}_\eps^K(\omega)$ is
\beg\label{dsigmaKFin}
\begin{aligned}
&\delta\hat{\Sigma}_{\eps}^{K}(\omega)\hat{\tau}_3=\frac{\lambda\Omega}{8}\int{d\eps'}\left\{
\delta\hat{g}_{\eps-\eps'}^K(\omega)D_{\eps'}^K+\left[\delta\hat{g}_{\eps-\eps'}^R(\omega)+\delta\hat{g}_{\eps-\eps'}^A(\omega)\right]\left(D_{\eps'}^R+D_{\eps'}^A\right)\right\}.
\end{aligned}
\en
\lang{Equations \eqref{ClosureRA} and \eqref{dsigmaKFin} close the system. Their solution determines the corrections to the normal and anomalous parts of the self-energy.} These equations determine the longitudinal pair susceptibility. The unknowns are the components of the self-energy parts, which can be conveniently parametrized as in equation \eqref{dSigmaRAK} in the main text.

\lang{We now specify the scalar functional of the solution that is used as the response amplitude.} For this purpose the electrode is driven by a uniform classical pair field of amplitude $h_s$, which in the
 parametrization \eqref{dSigmaRAK} means $b^{R}_{\rm ext}=b^{A}_{\rm ext}=h_s$, $a_{\rm ext}=0$ and
 $\psi^K_{\rm ext}=0$, in place of the tunneling source \eqref{Sourceh2}. The components $a^X_\eps$ and $b^X_\eps$
 below are the induced parts of the self-energy, i.e. the solution of \eqref{ClosureRA} and \eqref{dsigmaKFin}
 for this source. The induced self-energy has two components,
the anomalous and the normal one, both taken from the classical
(symmetrized) combination of the retarded and advanced blocks:
\beg\label{dDltInd}
\begin{aligned}
&\delta\Phi_{\rm ind}(\eps,\omega)=\frac{1}{2}
\left[b_\eps^{R}(\omega)+b_\eps^{A}(\omega)\right],\quad
\delta W_{\rm ind}(\eps,\omega)=\frac{1}{2}
\left[a_\eps^{R}(\omega)+a_\eps^{A}(\omega)\right],
\end{aligned}
\en
where, by \eqref{SigmaREqAnsatz} and \eqref{dSigmaRAK}, $b$ is the response
of $\Phi_\eps$ and $a$ that of $\eps Z_\eps$, up to a common sign. In
contrast to the BCS case both are functions of energy, so the
susceptibility requires a projection. In Eliashberg theory the single
physical amplitude of the order parameter is the spectral gap edge
$\Delta_g$, fixed by $\textrm{Re}\Delta(\eps)=\eps$, i.e.\ by the zero of
$\eta_\eps^2=(\eps Z_\eps)^2-\Phi_\eps^2$, the branch point of the
equilibrium propagator \eqref{GRclosure}. The gap-edge response is the
shift of this zero under the perturbation. Writing
$\eps Z_\eps\to\eps Z_\eps+\delta W_{\rm ind}$,
$\Phi_\eps\to\Phi_\eps+\delta\Phi_{\rm ind}$ and $\eps=\Delta_g+\chi(\omega)h_s$
with $h_s\ll\Delta_g$, and linearizing in $h_s$,
yields the following expression for the pair susceptibility
\beg\label{MyChi}
\chi(\omega)=\left[\frac{\delta\Phi_{\rm ind}-\Delta_g\,\delta Z_{\rm ind}}
{h_sZ^R_{\eps}\left(1-\partial_\eps\Delta_\eps\right)}\right]_{\eps=\Delta_g},
\en
with $\delta Z_{\rm ind}=\delta W_{\rm ind}/\eps$ and the overall sign of
the source and projection fixed by the static stability condition
$\chi(0)>0$. Equation \eqref{MyChi} is the linearization of
$\Delta=\Phi/Z$. \lang{The response of the mass renormalization and the response of the pairing vertex both contribute to the shift of the gap edge. At the edge, where $\eps Z_\eps=\Phi_\eps$, they enter with equal weight,}
$\Delta_\eps/\eps\to1$ up to $\textrm{Im}\Delta(\Delta_g)$, which is
exponentially small at $T\ll\Delta_g$.

\lang{The longitudinal pair susceptibility is the sum of the contributions of the Higgs mode and of the quasiparticle continuum \cite{DY2026}:}
\beg\label{ChiwomDe}
{\chi(\omega)=\frac{2\omega_{\rm H}{\mathsf Z}}{\omega_{\rm H}^2-(\omega+i0)^2}+\frac{2}{\pi}\int\limits_{2\Delta_g}^\infty \frac{\omega'\textrm{Im}\chi(\omega')}{\omega'^2-(\omega+i0)^2}d\omega'.}
\en
Parameter ${\mathsf Z}$ is the residue of the gap-edge susceptibility at the pole and fixes the fraction
$2{\mathsf Z}/\omega_{\rm H}\chi(0)$ of its spectral weight carried by the Higgs mode. The dc current has a pole at
the same frequency, but its residue is a different projection of the same mode, with the same dependence
$\propto\sqrt{\veps_{\rm b}\Delta_g}$ on the binding energy, and is computed below with the tunneling source
\eqref{Sourceh2}.

\section{Tunneling current}\label{AppendixC}
The current is defined by
 \beg\label{TunnelingCurrent}
 I_L=e\dot N_{\rm L}, 
 \en
 where
$N_{\rm L}=\sum_\sigma\int d^3\br\,\overline{\psi}_\sigma\psi_\sigma$ is the number of electrons in the left electrode
and $e>0$. Given the definition \eqref{TunnelingCurrent}, the current is positive when electrons flow from the right electrode (chemical potential higher by $eV$) into the left one, so that $I_LV$ is the power delivered by the voltage source to the left electrode. 
In terms of the Nambu components of the spinor $\Psi$ we have
$\overline\psi_\downarrow\psi_\downarrow=\Psi_2\Psi_2^\dagger=\hat{\mathbbm 1}-\Psi_2^\dagger\Psi_2$, hence
$\sum_\sigma\overline\psi_\sigma\psi_\sigma=\Psi_1^\dagger\Psi_1-\Psi_2^\dagger\Psi_2+{\rm const}$. 

\lang{We now express the particle number in terms of} the Keldysh component of $\check{G}(1,2)$. At coinciding points the Keldysh function gives
\beg\label{GK11}
G^K_{\alpha\alpha}(1,1)=-i\langle\Psi_\alpha\Psi_\alpha^\dagger\rangle+i\langle\Psi^\dagger_\alpha\Psi_\alpha\rangle
=2i\langle\Psi^\dagger_\alpha\Psi_\alpha\rangle+{\rm const}, 
\en
so that for the electron density we have
\beg
n_L(1)=\frac{1}{2i}\left[G^K_{11}(1,1)-G^K_{22}(1,1)\right]+{\rm const}=-\frac{i}{2}\,{\rm Tr}\,\hat{\cal G}^K(1,1)+{\rm const},
\en
with $\hat{\cal G}^K=\hat\tau_3\hat G^K$. Here and below ``const'' denotes terms that do not
depend on the state of the system. 

\lang{We next express $\hat{\cal G}^K$ in terms of the quasiclassical function $\hat{g}^K$. With the Wigner transformation}
\beg\label{AfterWigner}
\hat{\cal G}^K(1,1)=\int\frac{d\eps}{2\pi}\int\frac{d\bn}{4\pi}\int\frac{p^2dp}{2\pi^2}\hat{\cal G}^K_{\bp\eps}(\br,t), 
\en
and using the definition of the quasiclassical function, we find
\beg\label{nrt}
n_L(\br,t)=-\frac{\nu_F}{4}\int d\eps\int\frac{d\bn}{4\pi}{\rm Tr}\,\hat g^K_{\bn\eps}(\br,t)+{\rm const}. 
\en
For the uniform
left electrode, whose functions do not depend on $\bn$, integration over its volume gives
\beg\label{NumberL}
N_{\rm L}(t)=-\frac{\rho_{\rm L}}{4}\int d\eps\;{\rm Tr}\,\hat g^K_{L}(\epsilon,t)+{\rm const},
\en
where $\rho_{\rm L}=\nu_F\int d^3\br$ is the density of states per spin of the left electrode. Then, for the current we have
\beg\label{IgK}
I_L(t)=-\frac{e\rho_{\rm L}}{4}\int d\eps\;{\rm Tr}\,\left[\partial_t\hat{g}_L^K(\eps,t)\right].
\en
\lang{It is more convenient to express the time derivative in terms of the self-energy parts with the Eilenberger equation \eqref{eq:eilen}:}
\beg\label{Tr2sigma}
{\rm Tr}\,\left[\partial_t\hat{g}^K_{\eps}(t)\right]=-i{\rm Tr}\,\left\{\hat{\tau}_3\big[\Sc_\eps(t)\stackrel{\circ},\gc_\eps\big]_{-}^K\right\}-i{\rm Tr}\,\left\{\hat{\tau}_3\big[\delta\check{\sigma}_\eps(t)\stackrel{\circ},\gc_\eps\big]_{-}^K\right\}.
\en
\lang{The first term on the right-hand side conserves the number of particles and does not contribute to the current.} Given \eqref{SigmaTNeps} we find for the current the expression \eqref{TunnelingCurrentFin} in the main text.

We now need to expand the expression under the integral \eqref{TunnelingCurrentFin} up to the first order in $\gamma_T$. The first two contributions which we denote by $I_{1,{\rm qp}}$ and $I_{1J}(t)$ follow from \eqref{TunnelingCurrentFin} when we replace $\check{g}_L(\eps,t)$ with its equilibrium expression $\check{\cal G}_\eps$. For the first one we find 
\beg\label{TunnelingCurrent1}
\begin{aligned}
I_{1,{\rm qp}}&=\frac{1}{16e R}\int\limits_{-\infty}^\infty d\eps\;\left[\left(g_{\eps-eV}^R-g_{\eps+eV}^R\right)g_\eps^K+\left(g_{\eps-eV}^K-g_{\eps+eV}^K\right)g_\eps^A-g_\eps^R\left(g_{\eps-eV}^K-g_{\eps+eV}^K\right)-g_\eps^K\left(g_{\eps-eV}^A-g_{\eps+eV}^A\right)\right],
\end{aligned}
\en
which is equivalent to the expression \eqref{TunnelingCurrent3} in the main text.
In order to compute the second contribution to the current we need to use \eqref{GMepstime} and the answer is given by 
\eqref{IJoseph} in the main text. Finally, one can use the same formalism to derive the expression for the dc part of the current in the order $O(1/R^2)$ given by \eqref{Ipdc} in the main text. In that expression we used the following functions:
\beg\label{AuxIpdc}
\begin{aligned}
\delta f_\eps^{R(A)}&=\frac{a_\eps^{R(A)}(\omega)\left(g^{R(A)}_{\eps-\frac{\omega}{2}}f^{R(A)}_{\eps+\frac{\omega}{2}}+f^{R(A)}_{\eps-\frac{\omega}{2}}g^{R(A)}_{\eps+\frac{\omega}{2}}\right)-\tilde{b}_\eps^{R(A)}(\omega)\left(1+g^{R(A)}_{\eps-\frac{\omega}{2}}g^{R(A)}_{\eps+\frac{\omega}{2}}+f^{R(A)}_{\eps-\frac{\omega}{2}}f^{R(A)}_{\eps+\frac{\omega}{2}}\right)}{\eta^{R(A)}_{\eps+\frac{\omega}{2}}+\eta^{R(A)}_{\eps-\frac{\omega}{2}}}, \\
\delta f^K_\eps&=\delta f^R_\eps\,t_{\eps+\frac{\omega}{2}}-t_{\eps-\frac{\omega}{2}}\,\delta f^A_\eps+\frac{a_\eps^a(\omega)\left(g^R_{\eps-\frac{\omega}{2}}f^A_{\eps+\frac{\omega}{2}}+f^R_{\eps-\frac{\omega}{2}}g^A_{\eps+\frac{\omega}{2}}\right)-\tilde{b}_\eps^a(\omega)\left(1+g^R_{\eps-\frac{\omega}{2}}g^A_{\eps+\frac{\omega}{2}}+f^R_{\eps-\frac{\omega}{2}}f^A_{\eps+\frac{\omega}{2}}\right)}{\eta^R_{\eps-\frac{\omega}{2}}+\eta^A_{\eps+\frac{\omega}{2}}}.
\end{aligned}
\en
Here the source in
(\ref{dRKRA}) has been written as $\hat S^X_\eps=a^X_\eps\hat\tau_3+\tilde{b}^X_\eps\, i\hat\tau_2$, so that
\beg
\tilde{b}^X_\eps(\omega)=b^X_\eps(\omega)-\left(\frac{i\gamma_T}{2}\right)f^X_\eps,\qquad
a^a_\eps=a^K_\eps-a^R_\eps t_{\eps+\frac{\omega}{2}}+a^A_\eps t_{\eps-\frac{\omega}{2}},\qquad
\tilde{b}^a_\eps=\tilde{b}^K_\eps-\tilde{b}^R_\eps t_{\eps+\frac{\omega}{2}}+\tilde{b}^A_\eps t_{\eps-\frac{\omega}{2}},
\en
where $a_\eps^X(\omega)$ and $b_\eps^X(\omega)$ are the coefficients of the induced self-energy (\ref{dSigmaRAK}). 

\end{appendix}
\end{widetext}

\bibliography{eliedge2}

\begin{thebibliography}{53}%
\makeatletter
\providecommand \@ifxundefined [1]{%
 \@ifx{#1\undefined}
}%
\providecommand \@ifnum [1]{%
 \ifnum #1\expandafter \@firstoftwo
 \else \expandafter \@secondoftwo
 \fi
}%
\providecommand \@ifx [1]{%
 \ifx #1\expandafter \@firstoftwo
 \else \expandafter \@secondoftwo
 \fi
}%
\providecommand \natexlab [1]{#1}%
\providecommand \enquote  [1]{``#1''}%
\providecommand \bibnamefont  [1]{#1}%
\providecommand \bibfnamefont [1]{#1}%
\providecommand \citenamefont [1]{#1}%
\providecommand \href@noop [0]{\@secondoftwo}%
\providecommand \href [0]{\begingroup \@sanitize@url \@href}%
\providecommand \@href[1]{\@@startlink{#1}\@@href}%
\providecommand \@@href[1]{\endgroup#1\@@endlink}%
\providecommand \@sanitize@url [0]{\catcode `\\12\catcode `\$12\catcode
  `\&12\catcode `\#12\catcode `\^12\catcode `\_12\catcode `\%12\relax}%
\providecommand \@@startlink[1]{}%
\providecommand \@@endlink[0]{}%
\providecommand \url  [0]{\begingroup\@sanitize@url \@url }%
\providecommand \@url [1]{\endgroup\@href {#1}{\urlprefix }}%
\providecommand \urlprefix  [0]{URL }%
\providecommand \Eprint [0]{\href }%
\providecommand \doibase [0]{http://dx.doi.org/}%
\providecommand \selectlanguage [0]{\@gobble}%
\providecommand \bibinfo  [0]{\@secondoftwo}%
\providecommand \bibfield  [0]{\@secondoftwo}%
\providecommand \translation [1]{[#1]}%
\providecommand \BibitemOpen [0]{}%
\providecommand \bibitemStop [0]{}%
\providecommand \bibitemNoStop [0]{.\EOS\space}%
\providecommand \EOS [0]{\spacefactor3000\relax}%
\providecommand \BibitemShut  [1]{\csname bibitem#1\endcsname}%
\let\auto@bib@innerbib\@empty
\bibitem [{\citenamefont {Schmid}(1968)}]{ASchmid1968}%
  \BibitemOpen
  \bibfield  {author} {\bibinfo {author} {\bibfnamefont {A.}~\bibnamefont
  {Schmid}},\ }\bibfield  {title} {\enquote {\bibinfo {title} {The approach to
  equilibrium in a pure superconductor the relaxation of the {Cooper} pair
  density},}\ }\href {\doibase 10.1007/BF02422735} {\bibfield  {journal}
  {\bibinfo  {journal} {Physik der kondensierten Materie}\ }\textbf {\bibinfo
  {volume} {8}},\ \bibinfo {pages} {129} (\bibinfo {year} {1968})}\BibitemShut
  {NoStop}%
\bibitem [{\citenamefont {Volkov}\ and\ \citenamefont
  {Kogan}(1974)}]{VolkovKogan1974}%
  \BibitemOpen
  \bibfield  {author} {\bibinfo {author} {\bibfnamefont {A.~F.}\ \bibnamefont
  {Volkov}}\ and\ \bibinfo {author} {\bibfnamefont {S.~M.}\ \bibnamefont
  {Kogan}},\ }\bibfield  {title} {\enquote {\bibinfo {title} {Collisionless
  relaxation of the energy gap in superconductors},}\ }\href@noop {} {\bibfield
   {journal} {\bibinfo  {journal} {Sov. Phys. JETP}\ }\textbf {\bibinfo
  {volume} {38}},\ \bibinfo {pages} {1018} (\bibinfo {year} {1974})},\ \bibinfo
  {note} {[Zh. Eksp. Teor. Fiz. \textbf{65}, 2038 (1973)]}\BibitemShut
  {NoStop}%
\bibitem [{\citenamefont {Littlewood}\ and\ \citenamefont
  {Varma}(1981)}]{LittlewoodVarma1981}%
  \BibitemOpen
  \bibfield  {author} {\bibinfo {author} {\bibfnamefont {P.~B.}\ \bibnamefont
  {Littlewood}}\ and\ \bibinfo {author} {\bibfnamefont {C.~M.}\ \bibnamefont
  {Varma}},\ }\bibfield  {title} {\enquote {\bibinfo {title} {Gauge-invariant
  theory of the dynamical interaction of charge density waves and
  superconductivity},}\ }\href {\doibase 10.1103/PhysRevLett.47.811} {\bibfield
   {journal} {\bibinfo  {journal} {Phys. Rev. Lett.}\ }\textbf {\bibinfo
  {volume} {47}},\ \bibinfo {pages} {811} (\bibinfo {year} {1981})}\BibitemShut
  {NoStop}%
\bibitem [{\citenamefont {Littlewood}\ and\ \citenamefont
  {Varma}(1982)}]{LittlewoodVarma1982}%
  \BibitemOpen
  \bibfield  {author} {\bibinfo {author} {\bibfnamefont {P.~B.}\ \bibnamefont
  {Littlewood}}\ and\ \bibinfo {author} {\bibfnamefont {C.~M.}\ \bibnamefont
  {Varma}},\ }\bibfield  {title} {\enquote {\bibinfo {title} {Amplitude
  collective modes in superconductors and their coupling to charge-density
  waves},}\ }\href {\doibase 10.1103/PhysRevB.26.4883} {\bibfield  {journal}
  {\bibinfo  {journal} {Phys. Rev. B}\ }\textbf {\bibinfo {volume} {26}},\
  \bibinfo {pages} {4883} (\bibinfo {year} {1982})}\BibitemShut {NoStop}%
\bibitem [{\citenamefont {Volovik}\ and\ \citenamefont
  {Zubkov}(2014)}]{Volovik2014}%
  \BibitemOpen
  \bibfield  {author} {\bibinfo {author} {\bibfnamefont {G.~E.}\ \bibnamefont
  {Volovik}}\ and\ \bibinfo {author} {\bibfnamefont {M.~A.}\ \bibnamefont
  {Zubkov}},\ }\bibfield  {title} {\enquote {\bibinfo {title} {Higgs bosons in
  particle physics and in condensed matter},}\ }\href {\doibase
  10.1007/s10909-013-0905-7} {\bibfield  {journal} {\bibinfo  {journal}
  {Journal of Low Temperature Physics}\ }\textbf {\bibinfo {volume} {175}},\
  \bibinfo {pages} {486} (\bibinfo {year} {2014})}\BibitemShut {NoStop}%
\bibitem [{\citenamefont {Anderson}(2015)}]{Anderson2015}%
  \BibitemOpen
  \bibfield  {author} {\bibinfo {author} {\bibfnamefont {P.~W.}\ \bibnamefont
  {Anderson}},\ }\bibfield  {title} {\enquote {\bibinfo {title} {{Higgs},
  {Anderson} and all that},}\ }\href {\doibase 10.1038/nphys3247} {\bibfield
  {journal} {\bibinfo  {journal} {Nature Physics}\ }\textbf {\bibinfo {volume}
  {11}},\ \bibinfo {pages} {93} (\bibinfo {year} {2015})}\BibitemShut {NoStop}%
\bibitem [{\citenamefont {Pekker}\ and\ \citenamefont
  {Varma}(2015)}]{PekkerVarma2015}%
  \BibitemOpen
  \bibfield  {author} {\bibinfo {author} {\bibfnamefont {D.}~\bibnamefont
  {Pekker}}\ and\ \bibinfo {author} {\bibfnamefont {C.~M.}\ \bibnamefont
  {Varma}},\ }\bibfield  {title} {\enquote {\bibinfo {title} {{Amplitude/Higgs}
  modes in condensed matter physics},}\ }\href {\doibase
  10.1146/annurev-conmatphys-031214-014350} {\bibfield  {journal} {\bibinfo
  {journal} {Annu. Rev. Condens. Matter Phys.}\ }\textbf {\bibinfo {volume}
  {6}},\ \bibinfo {pages} {269} (\bibinfo {year} {2015})}\BibitemShut {NoStop}%
\bibitem [{\citenamefont {Moor}\ \emph {et~al.}(2017)\citenamefont {Moor},
  \citenamefont {Volkov},\ and\ \citenamefont {Efetov}}]{MoorVolkovEfetov2017}%
  \BibitemOpen
  \bibfield  {author} {\bibinfo {author} {\bibfnamefont {A.}~\bibnamefont
  {Moor}}, \bibinfo {author} {\bibfnamefont {A.~F.}\ \bibnamefont {Volkov}}, \
  and\ \bibinfo {author} {\bibfnamefont {K.~B.}\ \bibnamefont {Efetov}},\
  }\bibfield  {title} {\enquote {\bibinfo {title} {Amplitude {Higgs} mode and
  admittance in superconductors with a moving condensate},}\ }\href {\doibase
  10.1103/PhysRevLett.118.047001} {\bibfield  {journal} {\bibinfo  {journal}
  {Phys. Rev. Lett.}\ }\textbf {\bibinfo {volume} {118}},\ \bibinfo {pages}
  {047001} (\bibinfo {year} {2017})}\BibitemShut {NoStop}%
\bibitem [{\citenamefont {Phan}\ and\ \citenamefont
  {Chubukov}(2023)}]{ChubukovHiggs2023}%
  \BibitemOpen
  \bibfield  {author} {\bibinfo {author} {\bibfnamefont {D.}~\bibnamefont
  {Phan}}\ and\ \bibinfo {author} {\bibfnamefont {A.~V.}\ \bibnamefont
  {Chubukov}},\ }\bibfield  {title} {\enquote {\bibinfo {title} {Following the
  {Higgs} mode across the {BCS-BEC} crossover in two dimensions},}\ }\href
  {\doibase 10.1103/PhysRevB.107.134519} {\bibfield  {journal} {\bibinfo
  {journal} {Phys. Rev. B}\ }\textbf {\bibinfo {volume} {107}},\ \bibinfo
  {pages} {134519} (\bibinfo {year} {2023})}\BibitemShut {NoStop}%
\bibitem [{\citenamefont {Nosov}\ \emph {et~al.}(2025)\citenamefont {Nosov},
  \citenamefont {Andriyakhina},\ and\ \citenamefont {Burmistrov}}]{Nosov2025}%
  \BibitemOpen
  \bibfield  {author} {\bibinfo {author} {\bibfnamefont {P.~A.}\ \bibnamefont
  {Nosov}}, \bibinfo {author} {\bibfnamefont {E.~S.}\ \bibnamefont
  {Andriyakhina}}, \ and\ \bibinfo {author} {\bibfnamefont {I.~S.}\
  \bibnamefont {Burmistrov}},\ }\bibfield  {title} {\enquote {\bibinfo {title}
  {Spatially resolved dynamics of the amplitude {Schmid-Higgs} mode in
  disordered superconductors},}\ }\href {\doibase 10.1103/x12p-q7bj} {\bibfield
   {journal} {\bibinfo  {journal} {Phys. Rev. Lett.}\ }\textbf {\bibinfo
  {volume} {135}},\ \bibinfo {pages} {056001} (\bibinfo {year}
  {2025})}\BibitemShut {NoStop}%
\bibitem [{\citenamefont {Abrikosov}\ and\ \citenamefont
  {Gor'kov}(1961)}]{AG1961}%
  \BibitemOpen
  \bibfield  {author} {\bibinfo {author} {\bibfnamefont {A.~A.}\ \bibnamefont
  {Abrikosov}}\ and\ \bibinfo {author} {\bibfnamefont {L.~P.}\ \bibnamefont
  {Gor'kov}},\ }\bibfield  {title} {\enquote {\bibinfo {title} {Contribution to
  the theory of superconducting alloys with paramagnetic impurities},}\
  }\href@noop {} {\bibfield  {journal} {\bibinfo  {journal} {Sov. Phys. -
  JETP}\ }\textbf {\bibinfo {volume} {12}},\ \bibinfo {pages} {1243} (\bibinfo
  {year} {1961})}\BibitemShut {NoStop}%
\bibitem [{\citenamefont {Larkin}(1965)}]{Larkin1965B}%
  \BibitemOpen
  \bibfield  {author} {\bibinfo {author} {\bibfnamefont {A.~I.}\ \bibnamefont
  {Larkin}},\ }\bibfield  {title} {\enquote {\bibinfo {title} {Superconductor
  of small dimensions in a strong magnetic field},}\ }\href {http://ras.ru}
  {\bibfield  {journal} {\bibinfo  {journal} {Soviet Physics JETP}\ }\textbf
  {\bibinfo {volume} {21}},\ \bibinfo {pages} {153} (\bibinfo {year}
  {1965})}\BibitemShut {NoStop}%
\bibitem [{\citenamefont {Rusinov}(1969)}]{Rusinov1969a}%
  \BibitemOpen
  \bibfield  {author} {\bibinfo {author} {\bibfnamefont {A.~I.}\ \bibnamefont
  {Rusinov}},\ }\bibfield  {title} {\enquote {\bibinfo {title}
  {Superconductivity near a paramagnetic impurity},}\ }\href@noop {} {\bibfield
   {journal} {\bibinfo  {journal} {JETP Letters}\ }\textbf {\bibinfo {volume}
  {9}},\ \bibinfo {pages} {85} (\bibinfo {year} {1969})},\ \bibinfo {note}
  {[Zh. Eksp. Teor. Fiz. Pis'ma Red. \textbf{9}, 146--149 (1969)]}\BibitemShut
  {NoStop}%
\bibitem [{\citenamefont {Fominov}\ \emph {et~al.}(2011)\citenamefont
  {Fominov}, \citenamefont {Houzet},\ and\ \citenamefont
  {Glazman}}]{Fominov2011}%
  \BibitemOpen
  \bibfield  {author} {\bibinfo {author} {\bibfnamefont {Y.~V.}\ \bibnamefont
  {Fominov}}, \bibinfo {author} {\bibfnamefont {M.}~\bibnamefont {Houzet}}, \
  and\ \bibinfo {author} {\bibfnamefont {L.~I.}\ \bibnamefont {Glazman}},\
  }\bibfield  {title} {\enquote {\bibinfo {title} {Surface impedance of
  superconductors with weak magnetic impurities},}\ }\href {\doibase
  10.1103/PhysRevB.84.224517} {\bibfield  {journal} {\bibinfo  {journal} {Phys.
  Rev. B}\ }\textbf {\bibinfo {volume} {84}},\ \bibinfo {pages} {224517}
  (\bibinfo {year} {2011})}\BibitemShut {NoStop}%
\bibitem [{\citenamefont {Li}\ and\ \citenamefont {Dzero}(2024)}]{LiDzero2024}%
  \BibitemOpen
  \bibfield  {author} {\bibinfo {author} {\bibfnamefont {Y.}~\bibnamefont
  {Li}}\ and\ \bibinfo {author} {\bibfnamefont {M.}~\bibnamefont {Dzero}},\
  }\bibfield  {title} {\enquote {\bibinfo {title} {Amplitude {Higgs} mode in
  superconductors with magnetic impurities},}\ }\href {\doibase
  10.1103/PhysRevB.109.054520} {\bibfield  {journal} {\bibinfo  {journal}
  {Phys. Rev. B}\ }\textbf {\bibinfo {volume} {109}},\ \bibinfo {pages}
  {054520} (\bibinfo {year} {2024})}\BibitemShut {NoStop}%
\bibitem [{\citenamefont {Dzero}\ and\ \citenamefont
  {Kamenev}(2025)}]{Kamenev2025}%
  \BibitemOpen
  \bibfield  {author} {\bibinfo {author} {\bibfnamefont {M.}~\bibnamefont
  {Dzero}}\ and\ \bibinfo {author} {\bibfnamefont {A.}~\bibnamefont
  {Kamenev}},\ }\bibfield  {title} {\enquote {\bibinfo {title} {{Schmid-Higgs}
  mode in the presence of pair-breaking interactions},}\ }\href {\doibase
  10.1103/PhysRevB.111.174502} {\bibfield  {journal} {\bibinfo  {journal}
  {Phys. Rev. B}\ }\textbf {\bibinfo {volume} {111}},\ \bibinfo {pages}
  {174502} (\bibinfo {year} {2025})}\BibitemShut {NoStop}%
\bibitem [{\citenamefont {Barankov}\ and\ \citenamefont
  {Levitov}(2007)}]{Levitov2007}%
  \BibitemOpen
  \bibfield  {author} {\bibinfo {author} {\bibfnamefont {R.~A.}\ \bibnamefont
  {Barankov}}\ and\ \bibinfo {author} {\bibfnamefont {L.~S.}\ \bibnamefont
  {Levitov}},\ }\href@noop {} {\enquote {\bibinfo {title} {Excitation of the
  dissipationless {H}iggs mode in a fermionic condensate},}\ } (\bibinfo {year}
  {2007}),\ \Eprint {http://arxiv.org/abs/0704.1292} {arXiv:0704.1292}
  \BibitemShut {NoStop}%
\bibitem [{\citenamefont {Althüser}\ and\ \citenamefont
  {Uhrig}(2025)}]{Uhrig2025}%
  \BibitemOpen
  \bibfield  {author} {\bibinfo {author} {\bibfnamefont {J.}~\bibnamefont
  {Althüser}}\ and\ \bibinfo {author} {\bibfnamefont {G.~S.}\ \bibnamefont
  {Uhrig}},\ }\bibfield  {title} {\enquote {\bibinfo {title} {Collective modes
  in superconductors including {Coulomb} repulsion},}\ }\href {\doibase
  10.21468/SciPostPhys.19.3.067} {\bibfield  {journal} {\bibinfo  {journal}
  {SciPost Phys.}\ }\textbf {\bibinfo {volume} {19}},\ \bibinfo {pages} {067}
  (\bibinfo {year} {2025})}\BibitemShut {NoStop}%
\bibitem [{\citenamefont {Althüser}\ and\ \citenamefont
  {Uhrig}(2026)}]{Uhrig2026}%
  \BibitemOpen
  \bibfield  {author} {\bibinfo {author} {\bibfnamefont {J.}~\bibnamefont
  {Althüser}}\ and\ \bibinfo {author} {\bibfnamefont {G.~S.}\ \bibnamefont
  {Uhrig}},\ }\href@noop {} {\enquote {\bibinfo {title} {Secondary collective
  excitations in intermediate to strong-coupling superconductors},}\ }
  (\bibinfo {year} {2026}),\ \Eprint {http://arxiv.org/abs/2605.20059}
  {arXiv:2605.20059 [cond-mat.supr-con]} \BibitemShut {NoStop}%
\bibitem [{\citenamefont {Ferrell}(1969)}]{Ferrell1969}%
  \BibitemOpen
  \bibfield  {author} {\bibinfo {author} {\bibfnamefont {R.~A.}\ \bibnamefont
  {Ferrell}},\ }\bibfield  {title} {\enquote {\bibinfo {title} {Fluctuations
  and the superconducting phase transition: {II}. {O}nset of {Josephson}
  tunneling and paraconductivity of a junction},}\ }\href@noop {} {\bibfield
  {journal} {\bibinfo  {journal} {J. Low Temp. Phys.}\ }\textbf {\bibinfo
  {volume} {1}},\ \bibinfo {pages} {423} (\bibinfo {year} {1969})}\BibitemShut
  {NoStop}%
\bibitem [{\citenamefont {Scalapino}(1970)}]{Scalapino1970}%
  \BibitemOpen
  \bibfield  {author} {\bibinfo {author} {\bibfnamefont {D.~J.}\ \bibnamefont
  {Scalapino}},\ }\bibfield  {title} {\enquote {\bibinfo {title} {Pair
  tunneling as a probe of fluctuations in superconductors},}\ }\href@noop {}
  {\bibfield  {journal} {\bibinfo  {journal} {Phys. Rev. Lett.}\ }\textbf
  {\bibinfo {volume} {24}},\ \bibinfo {pages} {1052} (\bibinfo {year}
  {1970})}\BibitemShut {NoStop}%
\bibitem [{\citenamefont {Anderson}\ and\ \citenamefont
  {Goldman}(1970)}]{AndersonGoldman1970}%
  \BibitemOpen
  \bibfield  {author} {\bibinfo {author} {\bibfnamefont {J.~T.}\ \bibnamefont
  {Anderson}}\ and\ \bibinfo {author} {\bibfnamefont {A.~M.}\ \bibnamefont
  {Goldman}},\ }\bibfield  {title} {\enquote {\bibinfo {title} {Experimental
  determination of the pair susceptibility of a superconductor},}\ }\href@noop
  {} {\bibfield  {journal} {\bibinfo  {journal} {Phys. Rev. Lett.}\ }\textbf
  {\bibinfo {volume} {25}},\ \bibinfo {pages} {743} (\bibinfo {year}
  {1970})}\BibitemShut {NoStop}%
\bibitem [{\citenamefont {Carlson}\ and\ \citenamefont
  {Goldman}(1976)}]{CarlsonGoldman1976}%
  \BibitemOpen
  \bibfield  {author} {\bibinfo {author} {\bibfnamefont {R.~V.}\ \bibnamefont
  {Carlson}}\ and\ \bibinfo {author} {\bibfnamefont {A.~M.}\ \bibnamefont
  {Goldman}},\ }\bibfield  {title} {\enquote {\bibinfo {title} {Dynamics of the
  order parameter of superconducting aluminum films},}\ }\href {\doibase
  10.1007/BF00654825} {\bibfield  {journal} {\bibinfo  {journal} {J. Low Temp.
  Phys.}\ }\textbf {\bibinfo {volume} {25}},\ \bibinfo {pages} {67} (\bibinfo
  {year} {1976})}\BibitemShut {NoStop}%
\bibitem [{\citenamefont {Sch{\"o}n}\ and\ \citenamefont
  {Ambegaokar}(1979)}]{SchonAmbegaokar1979}%
  \BibitemOpen
  \bibfield  {author} {\bibinfo {author} {\bibfnamefont {G.}~\bibnamefont
  {Sch{\"o}n}}\ and\ \bibinfo {author} {\bibfnamefont {V.}~\bibnamefont
  {Ambegaokar}},\ }\bibfield  {title} {\enquote {\bibinfo {title} {Collective
  modes and nonequilibrium effects in current-carrying superconductors},}\
  }\href@noop {} {\bibfield  {journal} {\bibinfo  {journal} {Phys. Rev. B}\
  }\textbf {\bibinfo {volume} {19}},\ \bibinfo {pages} {3515} (\bibinfo {year}
  {1979})}\BibitemShut {NoStop}%
\bibitem [{\citenamefont {Aspen}\ and\ \citenamefont
  {Goldman}(1979)}]{AspenGoldman1979}%
  \BibitemOpen
  \bibfield  {author} {\bibinfo {author} {\bibfnamefont {F.}~\bibnamefont
  {Aspen}}\ and\ \bibinfo {author} {\bibfnamefont {A.~M.}\ \bibnamefont
  {Goldman}},\ }\bibfield  {title} {\enquote {\bibinfo {title} {Spin-flip
  scattering and the dynamics of the superconducting order parameter},}\
  }\href@noop {} {\bibfield  {journal} {\bibinfo  {journal} {Phys. Rev. Lett.}\
  }\textbf {\bibinfo {volume} {43}},\ \bibinfo {pages} {307} (\bibinfo {year}
  {1979})}\BibitemShut {NoStop}%
\bibitem [{\citenamefont {Lee}\ and\ \citenamefont
  {Steiner}(2023)}]{LeeSteiner2023}%
  \BibitemOpen
  \bibfield  {author} {\bibinfo {author} {\bibfnamefont {P.~A.}\ \bibnamefont
  {Lee}}\ and\ \bibinfo {author} {\bibfnamefont {J.~F.}\ \bibnamefont
  {Steiner}},\ }\bibfield  {title} {\enquote {\bibinfo {title} {Detection of
  collective modes in unconventional superconductors using tunneling
  spectroscopy},}\ }\href {\doibase 10.1103/PhysRevB.108.174503} {\bibfield
  {journal} {\bibinfo  {journal} {Phys. Rev. B}\ }\textbf {\bibinfo {volume}
  {108}},\ \bibinfo {pages} {174503} (\bibinfo {year} {2023})}\BibitemShut
  {NoStop}%
\bibitem [{\citenamefont {Awelewa}\ and\ \citenamefont
  {Dzero}(2026)}]{Awelewa2026}%
  \BibitemOpen
  \bibfield  {author} {\bibinfo {author} {\bibfnamefont {S.}~\bibnamefont
  {Awelewa}}\ and\ \bibinfo {author} {\bibfnamefont {M.}~\bibnamefont
  {Dzero}},\ }\bibfield  {title} {\enquote {\bibinfo {title} {Dynamics of the
  {Schmid}-{Higgs} mode in $d$-wave superconductors},}\ }\href {\doibase
  10.1103/r32f-xfj4} {\bibfield  {journal} {\bibinfo  {journal} {Phys. Rev. B}\
  }\textbf {\bibinfo {volume} {113}},\ \bibinfo {pages} {174523} (\bibinfo
  {year} {2026})}\BibitemShut {NoStop}%
\bibitem [{\citenamefont {Islam}\ \emph {et~al.}(2026)\citenamefont {Islam},
  \citenamefont {Awelewa}, \citenamefont {Chubukov},\ and\ \citenamefont
  {Dzero}}]{Kazi2026}%
  \BibitemOpen
  \bibfield  {author} {\bibinfo {author} {\bibfnamefont {K.~R.}\ \bibnamefont
  {Islam}}, \bibinfo {author} {\bibfnamefont {S.}~\bibnamefont {Awelewa}},
  \bibinfo {author} {\bibfnamefont {A.~V.}\ \bibnamefont {Chubukov}}, \ and\
  \bibinfo {author} {\bibfnamefont {M.}~\bibnamefont {Dzero}},\ }\bibfield
  {title} {\enquote {\bibinfo {title} {Spatially resolved collective modes in
  $d$-wave superconductors},}\ }\href {\doibase 10.1103/yp27-zldk} {\bibfield
  {journal} {\bibinfo  {journal} {Phys. Rev. B}\ }\textbf {\bibinfo {volume}
  {113}},\ \bibinfo {pages} {144514} (\bibinfo {year} {2026})}\BibitemShut
  {NoStop}%
\bibitem [{\citenamefont {Vallet}\ and\ \citenamefont
  {Cayssol}(2024)}]{ValletCayssol2024}%
  \BibitemOpen
  \bibfield  {author} {\bibinfo {author} {\bibfnamefont {P.}~\bibnamefont
  {Vallet}}\ and\ \bibinfo {author} {\bibfnamefont {J.}~\bibnamefont
  {Cayssol}},\ }\bibfield  {title} {\enquote {\bibinfo {title}
  {{Anderson-Higgs} amplitude mode in {Josephson} junctions},}\ }\href
  {\doibase 10.1103/PhysRevB.110.024517} {\bibfield  {journal} {\bibinfo
  {journal} {Phys. Rev. B}\ }\textbf {\bibinfo {volume} {110}},\ \bibinfo
  {pages} {024517} (\bibinfo {year} {2024})}\BibitemShut {NoStop}%
\bibitem [{\citenamefont {Lahiri}\ \emph {et~al.}(2025)\citenamefont {Lahiri},
  \citenamefont {Choi},\ and\ \citenamefont {Trauzettel}}]{Lahiri2025}%
  \BibitemOpen
  \bibfield  {author} {\bibinfo {author} {\bibfnamefont {A.}~\bibnamefont
  {Lahiri}}, \bibinfo {author} {\bibfnamefont {S.-J.}\ \bibnamefont {Choi}}, \
  and\ \bibinfo {author} {\bibfnamefont {B.}~\bibnamefont {Trauzettel}},\
  }\bibfield  {title} {\enquote {\bibinfo {title} {{AC} {Josephson} signatures
  of the superconducting {Higgs} mode},}\ }\href {\doibase 10.1103/qpnk-k9p1}
  {\bibfield  {journal} {\bibinfo  {journal} {Phys. Rev. B}\ }\textbf {\bibinfo
  {volume} {112}},\ \bibinfo {pages} {094516} (\bibinfo {year}
  {2025})}\BibitemShut {NoStop}%
\bibitem [{\citenamefont {Carbotte}(1990)}]{Carbotte1990}%
  \BibitemOpen
  \bibfield  {author} {\bibinfo {author} {\bibfnamefont {J.~P.}\ \bibnamefont
  {Carbotte}},\ }\bibfield  {title} {\enquote {\bibinfo {title} {Properties of
  boson-exchange superconductors},}\ }\href {\doibase
  10.1103/RevModPhys.62.1027} {\bibfield  {journal} {\bibinfo  {journal} {Rev.
  Mod. Phys.}\ }\textbf {\bibinfo {volume} {62}},\ \bibinfo {pages} {1027}
  (\bibinfo {year} {1990})}\BibitemShut {NoStop}%
\bibitem [{\citenamefont {Fulton}\ and\ \citenamefont
  {McCumber}(1968)}]{FultonMcCumber1968}%
  \BibitemOpen
  \bibfield  {author} {\bibinfo {author} {\bibfnamefont {T.~A.}\ \bibnamefont
  {Fulton}}\ and\ \bibinfo {author} {\bibfnamefont {D.~E.}\ \bibnamefont
  {McCumber}},\ }\bibfield  {title} {\enquote {\bibinfo {title} {dc {Josephson}
  effect for strong-coupling superconductors},}\ }\href {\doibase
  10.1103/PhysRev.175.585} {\bibfield  {journal} {\bibinfo  {journal} {Phys.
  Rev.}\ }\textbf {\bibinfo {volume} {175}},\ \bibinfo {pages} {585} (\bibinfo
  {year} {1968})}\BibitemShut {NoStop}%
\bibitem [{\citenamefont {Dzero}\ and\ \citenamefont
  {Yuzbashyan}(2026)}]{DY2026}%
  \BibitemOpen
  \bibfield  {author} {\bibinfo {author} {\bibfnamefont {M.}~\bibnamefont
  {Dzero}}\ and\ \bibinfo {author} {\bibfnamefont {E.~A.}\ \bibnamefont
  {Yuzbashyan}},\ }\href@noop {} {\enquote {\bibinfo {title} {Amplitude mode in
  {Eliashberg} superconductors},}\ } (\bibinfo {year} {2026}),\ \Eprint
  {http://arxiv.org/abs/2610.10826} {arXiv:2610.10826 [cond-mat.supr-con]}
  \BibitemShut {NoStop}%
\bibitem [{\citenamefont {Marsiglio}\ \emph {et~al.}(1988)\citenamefont
  {Marsiglio}, \citenamefont {Schossmann},\ and\ \citenamefont
  {Carbotte}}]{Carbotte1988}%
  \BibitemOpen
  \bibfield  {author} {\bibinfo {author} {\bibfnamefont {F.}~\bibnamefont
  {Marsiglio}}, \bibinfo {author} {\bibfnamefont {M.}~\bibnamefont
  {Schossmann}}, \ and\ \bibinfo {author} {\bibfnamefont {J.~P.}\ \bibnamefont
  {Carbotte}},\ }\bibfield  {title} {\enquote {\bibinfo {title} {Iterative
  analytic continuation of the electron self-energy to the real axis},}\ }\href
  {\doibase 10.1103/PhysRevB.37.4965} {\bibfield  {journal} {\bibinfo
  {journal} {Phys. Rev. B}\ }\textbf {\bibinfo {volume} {37}},\ \bibinfo
  {pages} {4965} (\bibinfo {year} {1988})}\BibitemShut {NoStop}%
\bibitem [{\citenamefont {Marsiglio}\ and\ \citenamefont
  {Carbotte}(1991)}]{Marsiglio1991}%
  \BibitemOpen
  \bibfield  {author} {\bibinfo {author} {\bibfnamefont {F.}~\bibnamefont
  {Marsiglio}}\ and\ \bibinfo {author} {\bibfnamefont {J.~P.}\ \bibnamefont
  {Carbotte}},\ }\bibfield  {title} {\enquote {\bibinfo {title} {Gap function
  and density of states in the strong-coupling limit for an electron-boson
  system},}\ }\href {\doibase 10.1103/PhysRevB.43.5355} {\bibfield  {journal}
  {\bibinfo  {journal} {Phys. Rev. B}\ }\textbf {\bibinfo {volume} {43}},\
  \bibinfo {pages} {5355} (\bibinfo {year} {1991})}\BibitemShut {NoStop}%
\bibitem [{\citenamefont {Marsiglio}(2020)}]{Marsiglio2020}%
  \BibitemOpen
  \bibfield  {author} {\bibinfo {author} {\bibfnamefont {F.}~\bibnamefont
  {Marsiglio}},\ }\bibfield  {title} {\enquote {\bibinfo {title} {{E}liashberg
  theory: A short review},}\ }\href {\doibase 10.1016/j.aop.2020.168102}
  {\bibfield  {journal} {\bibinfo  {journal} {Ann. Phys.}\ }\textbf {\bibinfo
  {volume} {417}},\ \bibinfo {pages} {168102} (\bibinfo {year}
  {2020})}\BibitemShut {NoStop}%
\bibitem [{\citenamefont {Matsunaga}\ \emph {et~al.}(2013)\citenamefont
  {Matsunaga}, \citenamefont {Hamada}, \citenamefont {Makise}, \citenamefont
  {Uzawa}, \citenamefont {Terai}, \citenamefont {Wang},\ and\ \citenamefont
  {Shimano}}]{Shimano2013}%
  \BibitemOpen
  \bibfield  {author} {\bibinfo {author} {\bibfnamefont {R.}~\bibnamefont
  {Matsunaga}}, \bibinfo {author} {\bibfnamefont {Y.~I.}\ \bibnamefont
  {Hamada}}, \bibinfo {author} {\bibfnamefont {K.}~\bibnamefont {Makise}},
  \bibinfo {author} {\bibfnamefont {Y.}~\bibnamefont {Uzawa}}, \bibinfo
  {author} {\bibfnamefont {H.}~\bibnamefont {Terai}}, \bibinfo {author}
  {\bibfnamefont {Z.}~\bibnamefont {Wang}}, \ and\ \bibinfo {author}
  {\bibfnamefont {R.}~\bibnamefont {Shimano}},\ }\bibfield  {title} {\enquote
  {\bibinfo {title} {{Higgs} amplitude mode in the {BCS} superconductors
  {${\mathrm{Nb}}_{1\mathrm{\text{-}}x}{\mathrm{Ti}}_{x}\mathrm{N}$} induced by
  terahertz pulse excitation},}\ }\href {\doibase
  10.1103/PhysRevLett.111.057002} {\bibfield  {journal} {\bibinfo  {journal}
  {Phys. Rev. Lett.}\ }\textbf {\bibinfo {volume} {111}},\ \bibinfo {pages}
  {057002} (\bibinfo {year} {2013})}\BibitemShut {NoStop}%
\bibitem [{\citenamefont {Matsunaga}\ \emph {et~al.}(2014)\citenamefont
  {Matsunaga}, \citenamefont {Tsuji}, \citenamefont {Fujita}, \citenamefont
  {Sugioka}, \citenamefont {Makise}, \citenamefont {Uzawa}, \citenamefont
  {Terai}, \citenamefont {Wang}, \citenamefont {Aoki},\ and\ \citenamefont
  {Shimano}}]{Shimano2014}%
  \BibitemOpen
  \bibfield  {author} {\bibinfo {author} {\bibfnamefont {R.}~\bibnamefont
  {Matsunaga}}, \bibinfo {author} {\bibfnamefont {N.}~\bibnamefont {Tsuji}},
  \bibinfo {author} {\bibfnamefont {H.}~\bibnamefont {Fujita}}, \bibinfo
  {author} {\bibfnamefont {A.}~\bibnamefont {Sugioka}}, \bibinfo {author}
  {\bibfnamefont {K.}~\bibnamefont {Makise}}, \bibinfo {author} {\bibfnamefont
  {Y.}~\bibnamefont {Uzawa}}, \bibinfo {author} {\bibfnamefont
  {H.}~\bibnamefont {Terai}}, \bibinfo {author} {\bibfnamefont
  {Z.}~\bibnamefont {Wang}}, \bibinfo {author} {\bibfnamefont {H.}~\bibnamefont
  {Aoki}}, \ and\ \bibinfo {author} {\bibfnamefont {R.}~\bibnamefont
  {Shimano}},\ }\bibfield  {title} {\enquote {\bibinfo {title} {Light-induced
  collective pseudospin precession resonating with {Higgs} mode in a
  superconductor},}\ }\href {\doibase 10.1126/science.1254697} {\bibfield
  {journal} {\bibinfo  {journal} {Science}\ }\textbf {\bibinfo {volume}
  {345}},\ \bibinfo {pages} {1145} (\bibinfo {year} {2014})}\BibitemShut
  {NoStop}%
\bibitem [{\citenamefont {Matsunaga}\ \emph {et~al.}(2017)\citenamefont
  {Matsunaga}, \citenamefont {Tsuji}, \citenamefont {Makise}, \citenamefont
  {Terai}, \citenamefont {Aoki},\ and\ \citenamefont
  {Shimano}}]{Matsunaga2017}%
  \BibitemOpen
  \bibfield  {author} {\bibinfo {author} {\bibfnamefont {R.}~\bibnamefont
  {Matsunaga}}, \bibinfo {author} {\bibfnamefont {N.}~\bibnamefont {Tsuji}},
  \bibinfo {author} {\bibfnamefont {K.}~\bibnamefont {Makise}}, \bibinfo
  {author} {\bibfnamefont {H.}~\bibnamefont {Terai}}, \bibinfo {author}
  {\bibfnamefont {H.}~\bibnamefont {Aoki}}, \ and\ \bibinfo {author}
  {\bibfnamefont {R.}~\bibnamefont {Shimano}},\ }\bibfield  {title} {\enquote
  {\bibinfo {title} {Polarization-resolved terahertz third-harmonic generation
  in a single-crystal superconductor {NbN}: Dominance of the {Higgs} mode
  beyond the {BCS} approximation},}\ }\href {\doibase
  10.1103/PhysRevB.96.020505} {\bibfield  {journal} {\bibinfo  {journal} {Phys.
  Rev. B}\ }\textbf {\bibinfo {volume} {96}},\ \bibinfo {pages} {020505(R)}
  (\bibinfo {year} {2017})}\BibitemShut {NoStop}%
\bibitem [{\citenamefont {Shimano}\ and\ \citenamefont
  {Tsuji}(2020)}]{ShimanoTsuji2020}%
  \BibitemOpen
  \bibfield  {author} {\bibinfo {author} {\bibfnamefont {R.}~\bibnamefont
  {Shimano}}\ and\ \bibinfo {author} {\bibfnamefont {N.}~\bibnamefont
  {Tsuji}},\ }\bibfield  {title} {\enquote {\bibinfo {title} {Higgs mode in
  superconductors},}\ }\href {\doibase
  10.1146/annurev-conmatphys-031119-050813} {\bibfield  {journal} {\bibinfo
  {journal} {Annu. Rev. Condens. Matter Phys.}\ }\textbf {\bibinfo {volume}
  {11}},\ \bibinfo {pages} {103} (\bibinfo {year} {2020})}\BibitemShut
  {NoStop}%
\bibitem [{\citenamefont {Larkin}\ and\ \citenamefont
  {Ovchinnikov}(1969)}]{Larkin1965}%
  \BibitemOpen
  \bibfield  {author} {\bibinfo {author} {\bibfnamefont {A.~I.}\ \bibnamefont
  {Larkin}}\ and\ \bibinfo {author} {\bibfnamefont {Y.~N.}\ \bibnamefont
  {Ovchinnikov}},\ }\bibfield  {title} {\enquote {\bibinfo {title}
  {Quasiclassical method in the theory of superconductivity},}\ }\href@noop {}
  {\bibfield  {journal} {\bibinfo  {journal} {Sov. Phys. - JETP}\ }\textbf
  {\bibinfo {volume} {28}},\ \bibinfo {pages} {1200} (\bibinfo {year}
  {1969})}\BibitemShut {NoStop}%
\bibitem [{\citenamefont {Kamenev}(2011)}]{Kamenev2011}%
  \BibitemOpen
  \bibfield  {author} {\bibinfo {author} {\bibfnamefont {A.}~\bibnamefont
  {Kamenev}},\ }\href {\doibase 10.1017/CBO9781139003667} {\emph {\bibinfo
  {title} {Field Theory of Non-Equilibrium Systems}}}\ (\bibinfo  {publisher}
  {Cambridge University Press},\ \bibinfo {year} {2011})\BibitemShut {NoStop}%
\bibitem [{\citenamefont {Eliashberg}(1972)}]{Eliashberg1972}%
  \BibitemOpen
  \bibfield  {author} {\bibinfo {author} {\bibfnamefont {G.~M.}\ \bibnamefont
  {Eliashberg}},\ }\bibfield  {title} {\enquote {\bibinfo {title} {Inelastic
  electron collisions and nonequilibrium stationary states in
  superconductors},}\ }\href@noop {} {\bibfield  {journal} {\bibinfo  {journal}
  {Sov. Phys. - JETP}\ }\textbf {\bibinfo {volume} {34}},\ \bibinfo {pages}
  {668} (\bibinfo {year} {1972})}\BibitemShut {NoStop}%
\bibitem [{\citenamefont {Larkin}\ and\ \citenamefont
  {Ovchinnikov}(1975)}]{LO1975}%
  \BibitemOpen
  \bibfield  {author} {\bibinfo {author} {\bibfnamefont {A.~I.}\ \bibnamefont
  {Larkin}}\ and\ \bibinfo {author} {\bibfnamefont {Y.~N.}\ \bibnamefont
  {Ovchinnikov}},\ }\bibfield  {title} {\enquote {\bibinfo {title} {Nonlinear
  conductivity of superconductors in the mixed state},}\ }\href@noop {}
  {\bibfield  {journal} {\bibinfo  {journal} {Sov. Phys. - JETP}\ }\textbf
  {\bibinfo {volume} {41}},\ \bibinfo {pages} {960} (\bibinfo {year}
  {1975})}\BibitemShut {NoStop}%
\bibitem [{\citenamefont {Larkin}\ and\ \citenamefont
  {Ovchinnikov}(1977)}]{LO1977}%
  \BibitemOpen
  \bibfield  {author} {\bibinfo {author} {\bibfnamefont {A.~I.}\ \bibnamefont
  {Larkin}}\ and\ \bibinfo {author} {\bibfnamefont {Y.~N.}\ \bibnamefont
  {Ovchinnikov}},\ }\bibfield  {title} {\enquote {\bibinfo {title} {Nonlinear
  effects during the motion of vortices in superconductors},}\ }\href@noop {}
  {\bibfield  {journal} {\bibinfo  {journal} {Sov. Phys. - JETP}\ }\textbf
  {\bibinfo {volume} {46}},\ \bibinfo {pages} {155} (\bibinfo {year}
  {1977})}\BibitemShut {NoStop}%
\bibitem [{\citenamefont {Larkin}\ and\ \citenamefont
  {Ovchinnikov}(1966)}]{LO1966}%
  \BibitemOpen
  \bibfield  {author} {\bibinfo {author} {\bibfnamefont {A.~I.}\ \bibnamefont
  {Larkin}}\ and\ \bibinfo {author} {\bibfnamefont {{\relax Yu}.~N.}\
  \bibnamefont {Ovchinnikov}},\ }\bibfield  {title} {\enquote {\bibinfo {title}
  {Tunnel effect between superconductors in an alternating field},}\
  }\href@noop {} {\bibfield  {journal} {\bibinfo  {journal} {Zh. Eksp. Teor.
  Fiz.}\ }\textbf {\bibinfo {volume} {51}},\ \bibinfo {pages} {1535} (\bibinfo
  {year} {1966})},\ \bibinfo {note} {[Sov. Phys. JETP \textbf{24}, 1035
  (1967)]}\BibitemShut {NoStop}%
\bibitem [{SM()}]{SM}%
  \BibitemOpen
  \bibinfo {note} {See Supplemental Material at [URL will be inserted by
  publisher] for the details of the numerical solution and for the dependence
  of the results on temperature.}\BibitemShut {Stop}%
\bibitem [{\citenamefont {Murakami}\ \emph {et~al.}(2016)\citenamefont
  {Murakami}, \citenamefont {Werner}, \citenamefont {Tsuji},\ and\
  \citenamefont {Aoki}}]{Murakami2016}%
  \BibitemOpen
  \bibfield  {author} {\bibinfo {author} {\bibfnamefont {Y.}~\bibnamefont
  {Murakami}}, \bibinfo {author} {\bibfnamefont {P.}~\bibnamefont {Werner}},
  \bibinfo {author} {\bibfnamefont {N.}~\bibnamefont {Tsuji}}, \ and\ \bibinfo
  {author} {\bibfnamefont {H.}~\bibnamefont {Aoki}},\ }\bibfield  {title}
  {\enquote {\bibinfo {title} {Multiple amplitude modes in strongly coupled
  phonon-mediated superconductors},}\ }\href@noop {} {\bibfield  {journal}
  {\bibinfo  {journal} {Phys. Rev. B}\ }\textbf {\bibinfo {volume} {93}},\
  \bibinfo {pages} {094509} (\bibinfo {year} {2016})}\BibitemShut {NoStop}%
\bibitem [{\citenamefont {Allen}\ and\ \citenamefont
  {Dynes}(1975)}]{AllenDynes1975}%
  \BibitemOpen
  \bibfield  {author} {\bibinfo {author} {\bibfnamefont {P.~B.}\ \bibnamefont
  {Allen}}\ and\ \bibinfo {author} {\bibfnamefont {R.~C.}\ \bibnamefont
  {Dynes}},\ }\bibfield  {title} {\enquote {\bibinfo {title} {Transition
  temperature of strong-coupled superconductors reanalyzed},}\ }\href {\doibase
  10.1103/PhysRevB.12.905} {\bibfield  {journal} {\bibinfo  {journal} {Phys.
  Rev. B}\ }\textbf {\bibinfo {volume} {12}},\ \bibinfo {pages} {905} (\bibinfo
  {year} {1975})}\BibitemShut {NoStop}%
\bibitem [{\citenamefont {Dynes}\ and\ \citenamefont
  {Rowell}(1975)}]{DynesRowell1975}%
  \BibitemOpen
  \bibfield  {author} {\bibinfo {author} {\bibfnamefont {R.~C.}\ \bibnamefont
  {Dynes}}\ and\ \bibinfo {author} {\bibfnamefont {J.~M.}\ \bibnamefont
  {Rowell}},\ }\bibfield  {title} {\enquote {\bibinfo {title} {Influence of
  electrons-per-atom ratio and phonon frequencies on the superconducting
  transition temperature of lead alloys},}\ }\href@noop {} {\bibfield
  {journal} {\bibinfo  {journal} {Phys. Rev. B}\ }\textbf {\bibinfo {volume}
  {11}},\ \bibinfo {pages} {1884} (\bibinfo {year} {1975})}\BibitemShut
  {NoStop}%
\bibitem [{\citenamefont {Gutowska}\ \emph {et~al.}(2024)\citenamefont
  {Gutowska}, \citenamefont {G{\'o}rnicka}, \citenamefont {W{\'o}jcik},
  \citenamefont {Klimczuk},\ and\ \citenamefont {Wiendlocha}}]{Gutowska2024}%
  \BibitemOpen
  \bibfield  {author} {\bibinfo {author} {\bibfnamefont {S.}~\bibnamefont
  {Gutowska}}, \bibinfo {author} {\bibfnamefont {K.}~\bibnamefont
  {G{\'o}rnicka}}, \bibinfo {author} {\bibfnamefont {P.}~\bibnamefont
  {W{\'o}jcik}}, \bibinfo {author} {\bibfnamefont {T.}~\bibnamefont
  {Klimczuk}}, \ and\ \bibinfo {author} {\bibfnamefont {B.}~\bibnamefont
  {Wiendlocha}},\ }\href@noop {} {\enquote {\bibinfo {title} {Anisotropic,
  multiband, and strong-coupling superconductivity of the
  {Pb$_{0.64}$Bi$_{0.36}$} alloy},}\ } (\bibinfo {year} {2024}),\ \Eprint
  {http://arxiv.org/abs/2411.18315} {arXiv:2411.18315} \BibitemShut {NoStop}%
\bibitem [{\citenamefont {Schrieffer}\ and\ \citenamefont
  {Wilkins}(1963)}]{SchriefferWilkins1963}%
  \BibitemOpen
  \bibfield  {author} {\bibinfo {author} {\bibfnamefont {J.~R.}\ \bibnamefont
  {Schrieffer}}\ and\ \bibinfo {author} {\bibfnamefont {J.~W.}\ \bibnamefont
  {Wilkins}},\ }\bibfield  {title} {\enquote {\bibinfo {title} {Two-particle
  tunneling processes between superconductors},}\ }\href@noop {} {\bibfield
  {journal} {\bibinfo  {journal} {Phys. Rev. Lett.}\ }\textbf {\bibinfo
  {volume} {10}},\ \bibinfo {pages} {17} (\bibinfo {year} {1963})}\BibitemShut
  {NoStop}%
\bibitem [{\citenamefont {{Ohio Supercomputer Center}}(1987)}]{OSC1987}%
  \BibitemOpen
  \bibfield  {author} {\bibinfo {author} {\bibnamefont {{Ohio Supercomputer
  Center}}},\ }\href@noop {} {}\bibinfo {howpublished}
  {\url{http://osc.edu/ark:/19495/f5s1ph73}} (\bibinfo {year}
  {1987})\BibitemShut {NoStop}%
\end{thebibliography}%

\end{document}